\documentclass{JFM-FLM_Au}

\usepackage{amsmath,amssymb,bm,mathtools}
\usepackage{graphicx}
\usepackage{booktabs,array}
\usepackage{natbib}
\graphicspath{{./figures/}}
\hypersetup{
  pdftitle={Regularised moment equations in strong shock waves},
  pdfauthor={Ehsan Roohi},
  colorlinks=true,
  linkcolor=blue,
  citecolor=blue,
  urlcolor=blue
}

\providecommand{\Ma}{\mathit{Ma}}
\newcommand{\Pra}{\mathit{Pr}}
\newcommand{\dd}{\mathrm{d}}
\newcommand{\nh}{\hat{n}}
\newcommand{\lone}{\ell_1}
\newcommand{\lamone}{\lambda_1}
\newcommand{\avg}[1]{\langle #1\rangle}
\newcommand{\avgG}[1]{\langle #1\rangle_{G}}
\newcommand{\Nmat}{\mathsfbi{N}}
\newcommand{\Uvec}{\boldsymbol{U}}
\newcommand{\brhs}{\boldsymbol{b}}
\newcommand{\lnull}{\boldsymbol{l}}
\newcommand{\rnull}{\boldsymbol{r}}
\newcommand{\Mx}{\mathcal{M}}

\makeatletter
\def\oddabsfooterflag{\hbox to \textwidth{\hfill{\cppagefont\thepage}}}
\def\evenabsfooterflag{\hbox to \textwidth{{\cppagefont\thepage}\hfill}}
\def\pagelimitfooter{\hbox to \textwidth{\hfill{\cppagefont\thepage}}}
\def\ps@headings{\let\@mkboth\markboth
  \def\@oddhead{\hfill{\itshape\@righttitle}\hfill}%
  \def\@evenhead{\hfill\itshape\@lefttitle\hfill}%
  \def\@oddfoot{\hbox to \textwidth{\hfill{\cppagefont\thepage}}}%
  \def\@evenfoot{\hbox to \textwidth{{\cppagefont\thepage}\hfill}}%
  \def\sectionmark##1{\markboth{##1}{}}%
  \def\subsectionmark##1{\markright{##1}}}
\makeatother

\lefttitle{E. Roohi}
\righttitle{Regularised moment equations in strong shock waves}

\title{Regularised moment equations in strong shock waves: a kinetic-precursor closure and the origin of kinks}

\author{Ehsan Roohi\aff{1}}

\affiliation{\aff{1}Department of Mechanical and Industrial Engineering, University of Massachusetts Amherst,\\160 Governors Drive, Amherst, MA 01003, USA}

\corresau{Ehsan Roohi, \email{roohie@umass.edu}}

\begin{document}
\maketitle
\pagestyle{headings}

\begin{abstract}
Regularised moment equations describe weak shocks well but become inaccurate, and hard to solve, as the Mach number grows. We relate this to the returning molecules, those that travel upstream. Kinetic solutions at Mach 3--20 for two relaxation models and hard spheres show that where the density has completed $0.1\,\%$ of its rise only $0.03$--$0.1\,\%$ of the molecules are returning, yet at Mach 5 and above they carry $75$--$91\,\%$ of the stress and heat flux and almost all higher moments that the regularised 13- and 26-moment equations (R13, R26) must close. Conservation makes their number proportional to the density rise, with a factor set by the collision model. A gradient closure cannot represent this population. We compute it by integrating the kinetic equation along 8 or 16 negative velocities and use its moments to close the equations ahead of the shock. For the Shakhov model, R13 with this closure has grid-converged solutions from Mach 3 to 20 and recovers the precursor, with temperature rise and heat flux within $0.4$--$3.4\,\%$ of the kinetic values at $1\,\%$ and $0.1\,\%$ of the density rise. No coefficient is fitted; the blending interval was chosen from kinetic solutions. For R26, a closure about a bimodal distribution halves the stress error in the shock core but overestimates the thickness at Mach 20 by $14\,\%$, against $2\,\%$ for R13. Its profile has a weak kink at an interior singular point of the steady equations, which can be located on kinetic profiles before the moment equations are solved.
\end{abstract}


\section{Introduction}
\label{sec:intro}

The structure of a plane shock wave is the simplest flow in which a gas is far from local equilibrium without any wall. For that reason it has served as the standard test of every extension of gas dynamics beyond the Navier--Stokes--Fourier equations. The moment method of \citet{Grad1949} replaces the distribution function of the molecular velocities by a finite set of its moments. Its 13-moment equations are hyperbolic and have no continuous shock profile above a Mach number of 1.65 \citep{Grad1952}; larger hyperbolic systems raise this limit only slowly \citep{Weiss1995,BoillatRuggeri1998}. The regularised 13-moment equations (R13) of \citet{StruchtrupTorrilhon2003} add gradient expressions for the three moments that the 13-moment equations do not determine, and their shock profiles are smooth at every Mach number \citep{TorrilhonStruchtrup2004}. The regularised 26-moment equations (R26) of \citet{GuEmerson2009} extend the regularisation to 26 moments. Both systems are accurate and economical in slow rarefied flows \citep{GuEmerson2009,Torrilhon2016}.

In shock waves the agreement of R13 with molecular simulations is quantitative only up to a Mach number of about 3 \citep{TorrilhonStruchtrup2004}. \citet{Timokhin2015,Timokhin2017} compared several variants of R13 with direct simulation Monte Carlo (DSMC) up to Mach numbers of 8 to 10. They found that the errors are largest at the beginning of the upstream, supersonic part of the profile, and that some variants develop kinks inside the shock whose cause they left open. For 26 moments we have not found a published shock profile above a Mach number of 3. Recent work replaces the R13 closure by neural networks trained on DSMC shock data \citep{SongEtAl2026}. This improves the profiles, but it does not say which physical process the gradient closure misses. Other routes to strong shocks with moment equations include methods built on a bimodal distribution \citep{Muckenfuss1962,Salwen1964}, a modification of Grad's 13-moment method \citep{Ohr2001}, globally hyperbolic regularisations of Grad's hierarchy \citep{CaiFanLi2014,Cai2021}, maximum-entropy closures \citep{Levermore1996,McDonaldTorrilhon2013} and quadrature-based closures \citep{FoxLaurent2022}.

The upstream side of a strong shock has been known for a long time to be the difficult one. \citet{MottSmith1951} described the gas there as a mixture of a cold supersonic stream and a hot subsonic one. \citet{Holway1964} showed that the Hermite expansion on which Grad's method rests converges only if the distribution decays faster than the square root of the local Maxwellian. Hot molecules in cold gas violate this condition once the temperature ratio exceeds two, that is above a Mach number of 1.94 \citep{Weiss1996,CaiTorrilhon2019}. \citet{CaiTorrilhon2019} solved globally hyperbolic moment systems with up to 120 moments and found that the front part of the shock does not improve as moments are added. On the kinetic side, \citet{LiepmannNarasimhaChahine1962} computed the shock structure of the relaxation model from its integral form, \citet{Narasimha1968} gave asymptotic solutions for the distribution function in a weak shock, and \citet{ElliottBaganoff1974} solved the Boltzmann equation at the upstream and downstream singular points. In a recent study \citep{RoohiGaussian2026} we measured the mass fraction of the molecules that move upstream in relaxation-model and DSMC shocks and related its decay to the dependence of the free path on molecular speed. That study did not consider moment equations.

The distribution function gives a second view of the same difficulty. \citet{TimokhinBondar2025} reconstructed the distribution function from DSMC values of the moments, using the forms that underlie the Navier--Stokes--Fourier, Burnett, Grad 13-moment and R13 equations. At a Mach number of 8 all of them were poor in the low-density front of the shock, where they oscillate and become negative, and the R13 form was the worst. No remedy has been proposed.

Two terms are used throughout. The \textit{returning molecules} are the molecules that move upstream in the frame of the shock. The \textit{precursor} is the region ahead of the shock in which the density has completed less than about a tenth of its rise. We address three questions. First, how much of each moment in the hierarchy, from the density to the fifth-order moments that R26 closes, is carried by the returning molecules, and why does the answer differ between collision models? Second, if these molecules are supplied to the moment equations by integrating the kinetic equation along a few negative velocities, do R13 and R26 then have accurate, grid-converged shock profiles at high Mach numbers? Third, when a profile has a kink, where does it come from?

Section~\ref{sec:returning} shows, from five sets of kinetic solutions, that in the precursor a fraction of order $10^{-3}$ of the molecules carries most of the stress and heat flux and practically all of the higher moments. Compared with \citet{RoohiGaussian2026}, the new elements are these shares for every moment of the hierarchy and a relation, based on the three conserved fluxes, between the number of returning molecules and the local rise of the density. Section~\ref{sec:moments} states the moment equations and shows that their gradient closures are too small by one to two orders of magnitude where the returning molecules dominate. Section~\ref{sec:kp} introduces a closure that computes the returning molecules from the kinetic equation and uses them only in the precursor. We call it the kinetic-precursor (KP) closure. With it, R13 for the Shakhov model has grid-converged solutions from Mach 3 to 20. No closure coefficient is fitted, but three choices were made with the kinetic solutions in view: the interval in which the closure acts, the shape of the weight within it, and the omission of one term of the R13 closure. Section~\ref{sec:r26} treats R26. A closure about a bimodal distribution gives the most accurate profiles we obtained without fitting, and these profiles have a weak kink. We show that the kink lies at an interior singular point of the steady equations, identify the wave speed that vanishes there, and show that the solution meets the compatibility condition at this point but leaves it on a different branch.

The moment equations of this paper are those of the Shakhov relaxation model with the viscosity law of Maxwell molecules, and they are compared with discrete-velocity solutions of the same model. The hard-sphere Boltzmann solutions serve a different purpose: they show which findings of \S\,\ref{sec:returning} hold for the Boltzmann collision integral and which belong to the relaxation model.

\section{Kinetic solutions}
\label{sec:kinetic}

\subsection{Shock wave, units and moments}
\label{sec:units}

A monatomic gas flows in the $x$ direction through a steady plane shock. Far upstream it has density $\rho_1$, temperature $T_1$ and velocity $u_1=\Ma\,(5RT_1/3)^{1/2}$, where $\Ma$ is the Mach number and $R$ the specific gas constant. Far downstream it reaches the Rankine--Hugoniot state $(\rho_2,T_2,u_2)$. The distribution function $f(x,\boldsymbol{v})$ of the molecular velocity $\boldsymbol{v}$ is symmetric about the $x$ axis. We write $v$ for the velocity component along $x$ (denoted $v_x$ in the figures), $c=v-u$ for the peculiar velocity along $x$, $r$ for the speed normal to $x$ and $C^2=c^2+r^2$. Angle brackets denote $\avg{\Psi}=\int\Psi f\,\dd\boldsymbol{v}$, and $\theta=RT$. The pressure is $p=\rho\theta$.

Lengths are measured in
\begin{equation}
\lone=\frac{\mu_1}{\rho_1\sqrt{RT_1}},
\label{eq:l1}
\end{equation}
where $\mu_1$ is the upstream viscosity, densities in $\rho_1$, velocities in $\sqrt{RT_1}$ and temperatures in $T_1$. For hard spheres of diameter $d$ the upstream mean free path is $\lamone=1/(\sqrt{2}\pi n_1 d^2)$, with $n_1$ the number density, and the Chapman--Enskog viscosity of hard spheres gives $\lone=0.796\,\lamone$ \citep{ChapmanCowling1970}. Two derived quantities are used throughout. The normalised density
\begin{equation}
\nh=\frac{\rho-\rho_1}{\rho_2-\rho_1}
\label{eq:nhat}
\end{equation}
measures the position inside the shock independently of its thickness, and $\delta_\rho=(\rho_2-\rho_1)/\max(\dd\rho/\dd x)$ is the density thickness. Profiles are shifted so that $\nh=1/2$ at $x=x_\rho$. The temperature rise is $(T-T_1)/(T_2-T_1)$.

Besides $\rho$, $u$ and $T$ we use the moments of \citet{GuEmerson2009}, reduced to one dimension:
\begin{subequations}
\label{eq:moments}
\begin{align}
\sigma &= \avg{c^2-\tfrac13 C^2}, &
q &= \tfrac12\avg{C^2 c}, \\
m &= \avg{c^3-\tfrac35\,cC^2}, &
R &= \avg{(C^2-7\theta)(c^2-\tfrac13 C^2)}, &
\Delta &= \avg{C^4}-15\rho\theta^2, \\
\phi &= \avg{c^4-\tfrac67\,c^2C^2+\tfrac{3}{35}C^4}, &
\psi &= \avg{(C^2-9\theta)(c^3-\tfrac35\,cC^2)}, &
\Omega &= \avg{(C^4-14\theta C^2)\,c}.
\end{align}
\end{subequations}
In the notation of \citet{GuEmerson2009} these are $\sigma=\sigma_{xx}$, $q=q_x$, $m=m_{xxx}$, $R=R_{xx}$, $\phi=\phi_{xxxx}$, $\psi=\psi_{xxx}$ and $\Omega=\Omega_x$, and the figures carry these subscripts. The symbol $R$ without argument denotes the moment from here on; the gas constant appears only in the product $RT$. All moments in (\ref{eq:moments}) vanish for a Maxwellian. R13 transports $\rho,u,T,\sigma,q$ and closes $m$, $R$, $\Delta$. R26 transports $m$, $R$, $\Delta$ as well and closes $\phi$, $\psi$, $\Omega$.

\subsection{Kinetic models}
\label{sec:models}

The relaxation models read
\begin{equation}
v\,\frac{\partial f}{\partial x}=\frac{f^{*}-f}{\tau},\qquad \tau=\frac{\mu}{p}.
\label{eq:relax}
\end{equation}
For the Bhatnagar--Gross--Krook (BGK) model \citep{BGK1954} the target $f^{*}$ is the local Maxwellian $f_M$ and the Prandtl number is $\Pra=1$. For the model of \citet{Shakhov1968},
\begin{equation}
f^{*}=f_M\left[1+\frac{(1-\Pra)\,q\,c}{5\,p\,\theta}\left(\frac{C^2}{\theta}-5\right)\right],\qquad \Pra=\frac23 .
\label{eq:shakhov}
\end{equation}
We use the viscosity law of Maxwell molecules, $\mu\propto T$, so that $\tau=1/\rho$ in the units above. The collision frequency $1/\tau$ of these models does not depend on the speed of the molecule. This property will matter in \S\,\ref{sec:returning}. The hard-sphere Boltzmann equation is the second kinetic description. Its collision frequency grows with molecular speed, and its viscosity follows $\mu\propto T^{1/2}$. The two descriptions thus differ in the collision model and in the viscosity law. For the precursor it is the collision model that matters: a relaxation model has the same kind of precursor whatever its viscosity law \citep{RoohiGaussian2026}.

Because of the axial symmetry the relaxation models can be solved for reduced distributions. We use
\begin{equation}
g=\int f\,\dd^2 r,\qquad k=\int r^2 f\,\dd^2 r,\qquad l=\int r^4 f\,\dd^2 r,
\label{eq:reduced}
\end{equation}
which are functions of $x$ and $v$ and contain every moment in (\ref{eq:moments}).

\subsection{Reference solutions}
\label{sec:references}

Table~\ref{tab:solutions} lists the five sets of kinetic solutions. The relaxation models are solved by a discrete-velocity method (DVM) of fourth order in $x$ on a uniform grid of spacing $0.025\,\lone$ with a velocity spacing of $0.25\sqrt{RT_1}$. The upstream boundary lies $130\,\lone$ ahead of the shock at $\Ma=3$ and $710\,\lone$ at $\Ma=20$. The mass, momentum and energy fluxes are constant to better than $10^{-9}$. The reduced distributions $g$, $k$ and $l$ are recomputed from the converged DVM fields by integrating (\ref{eq:relax}) along each velocity; their moments agree with those of the DVM solution to $10^{-10}$.

For hard spheres we use three solutions obtained by different methods. The first is a DSMC calculation with the no-time-counter collision scheme of \citet{Bird1994}, 48 independent ensembles, collision cells of $0.00625\,\lamone$ and $16\,000$ simulated molecules per $\lamone$ upstream. Moments are sampled before and after each collision step and averaged, which removes the first-order time-step error of the non-conserved moments; the three fluxes are then constant to $5\times10^{-5}$. The second is a deterministic solution of the Boltzmann equation by the conservative projection method of \citet{Tcheremissine2006}, in our own implementation on graphics processors; we call it the projection solution. At Mach numbers of 15 and 20 it agrees with DSMC in all nine profiles $\rho,u,T,T_x,\sigma,q,m,R,\Delta$ within $0.3\,\%$, where the difference is divided by the jump across the shock for $\rho$, $u$, $T$ and $T_x$ and by the largest magnitude for the others, and $RT_x=\theta+\sigma/\rho$ defines the temperature $T_x$ of the motion along $x$. The third is a solution of the same equation by a physics-informed neural network \citep[PINN;][]{Raissi2019} that is trained on the residual of the equation alone. It uses the method of \citet{RoohiPINN2026}, extended here to the hard-sphere collision integral; we call it the PINN solution. For $\phi$, $\psi$ and $\Omega$ the DSMC calculations were repeated with the same parameters and random seeds, sampling in addition the averages of $v^5$, $v^3r^2$ and $vr^4$; at $\Ma=8$ these values come from 36 independent ensembles. The moments sampled before were reproduced to round-off at $\Ma=3$ and $20$ and within three standard errors at $\Ma=8$, and the new values agree with the projection solution to $0.1$--$0.5\,\%$ of their range. DSMC provides $g$ at positions $0.5\,\lamone$ apart, the projection solution the complete distribution function, and the PINN solution the distribution function at any position. For the projection solution the distribution function is that of the last time step, not a time average, whereas the moment profiles are time averages.

\begin{table}
\begin{center}
\def~{\hphantom{0}}
\begin{tabular}{llll}
\toprule
Solution & Collision model & Viscosity law & Mach numbers \\
\midrule
DVM & Shakhov, $\Pra=2/3$ & $\mu\propto T$ & 2, 3, 5, 7, 8, 10, 12, 15, 20, 30, 40 \\
DVM & BGK, $\Pra=1$ & $\mu\propto T$ & 2, 5, 7, 8, 10, 12, 15, 20, 30, 40, 50 \\
DSMC & hard spheres & $\mu\propto T^{1/2}$ & 3, 5, 8, 15, 20 \\
Boltzmann, conservative projection & hard spheres & $\mu\propto T^{1/2}$ & 3, 8, 15, 20 \\
Boltzmann, PINN & hard spheres & $\mu\propto T^{1/2}$ & 3, 5, 8, 10, 15 \\
\bottomrule
\end{tabular}
\caption{Kinetic solutions used in this paper. The figures show Mach numbers from 3 to 20; the tests of the closures on DVM fields (\S\S\,\ref{sec:apriori} and \ref{sec:construction}) use all the DVM solutions.}
\label{tab:solutions}
\end{center}
\end{table}

The two molecular models give shocks of very different thickness in the unit $\lone$. At Mach numbers of 3, 8 and 20 the density thickness of the Shakhov solution is $5.76$, $10.63$ and $25.21\,\lone$, and that of the hard-sphere solutions is $3.53$--$3.55$, $2.85$--$2.86$ and $2.77$--$2.78\,\lone$. The difference follows from the viscosity laws: the hot gas of a strong shock is much more viscous for $\mu\propto T$ than for $\mu\propto T^{1/2}$. Whenever the two models appear in one figure we therefore plot against $\nh$, or against $x$ scaled with the density thickness of each curve.

\section{Returning molecules ahead of the shock}
\label{sec:returning}

In the frame of the shock the upstream gas is a cold beam of velocity $u_1$, and at $\Ma\ge3$ practically none of its own molecules has $v<0$. A molecule that is found ahead of the shock with $v<0$ has therefore come from the hot side, directly or through collisions. These are the returning molecules. Their density is $\varepsilon=\int_{v<0}g\,\dd v$ and their share of the local density is $\varepsilon/\rho$.

\subsection{How many molecules return}
\label{sec:howmany}

\begin{figure}
\centering
\includegraphics[width=0.86\textwidth]{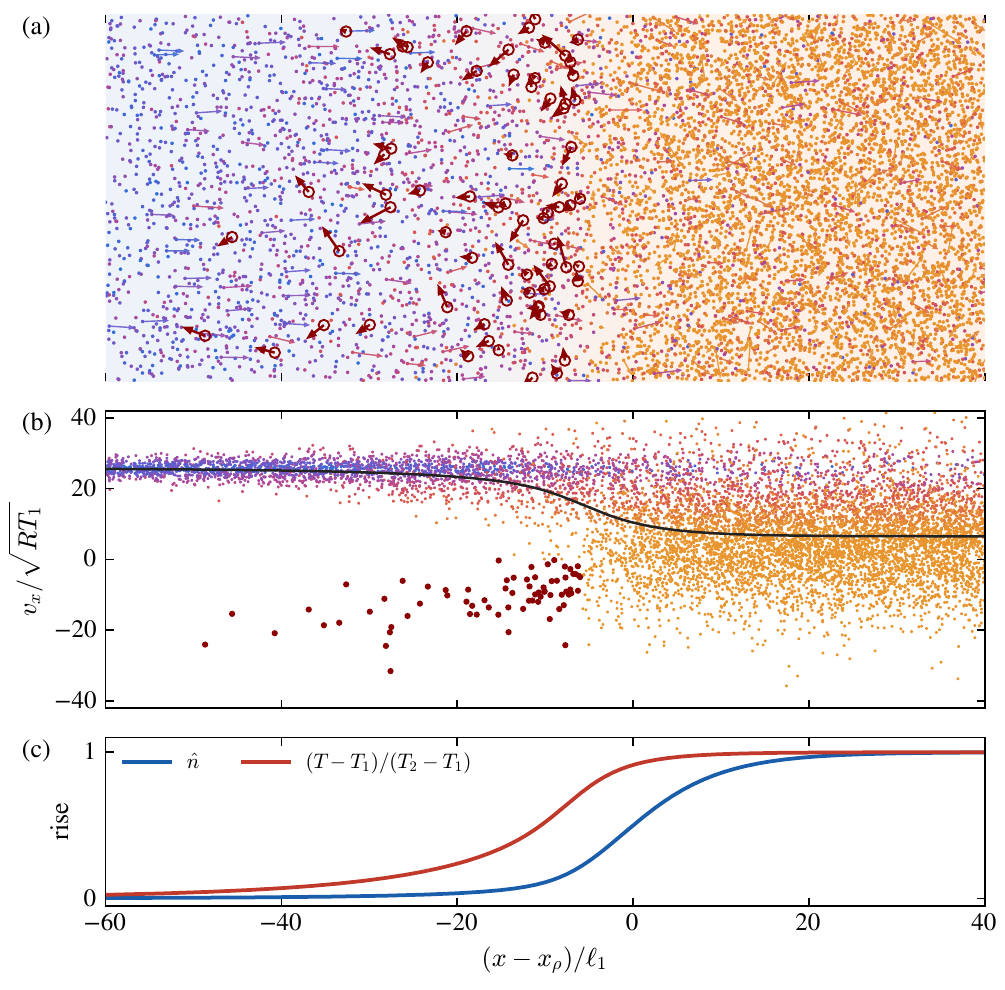}
\caption{Molecules in a shock wave at $\Ma=20$, sampled from the BGK solution. (\textit{a}) Positions of $9000$ molecules in a slab of arbitrary height; colour gives the kinetic energy in the frame of the upstream gas, from blue (cold beam) to orange (hot gas), and arrows give the velocity of a subset. Circles and dark-red arrows mark the molecules with $v<0$ ahead of $x-x_\rho=-6\,\lone$. The background shading shows the temperature rise. (\textit{b}) The same molecules in the plane of position and velocity; the black line is the mean velocity $u$. (\textit{c}) Normalised density $\nh$ and temperature rise.}
\label{fig:molecules}
\end{figure}

Figure~\ref{fig:molecules} shows a sample of $9000$ molecules drawn from the BGK solution at $\Ma=20$. Of the sampled molecules ahead of $x-x_\rho=-6\,\lone$, $71$ have $v<0$, and $19$ of these are more than $20\,\lone$ ahead of the midpoint. In the plane of $x$ and $v$ (figure~\ref{fig:molecules}\textit{b}) they form a sparse group that is separated from the beam by more than $u_1$. The temperature starts to rise far ahead of the density (figure~\ref{fig:molecules}\textit{c}), where these few molecules are the only sign of the shock.

\begin{figure}
\centering
\includegraphics[width=0.92\textwidth]{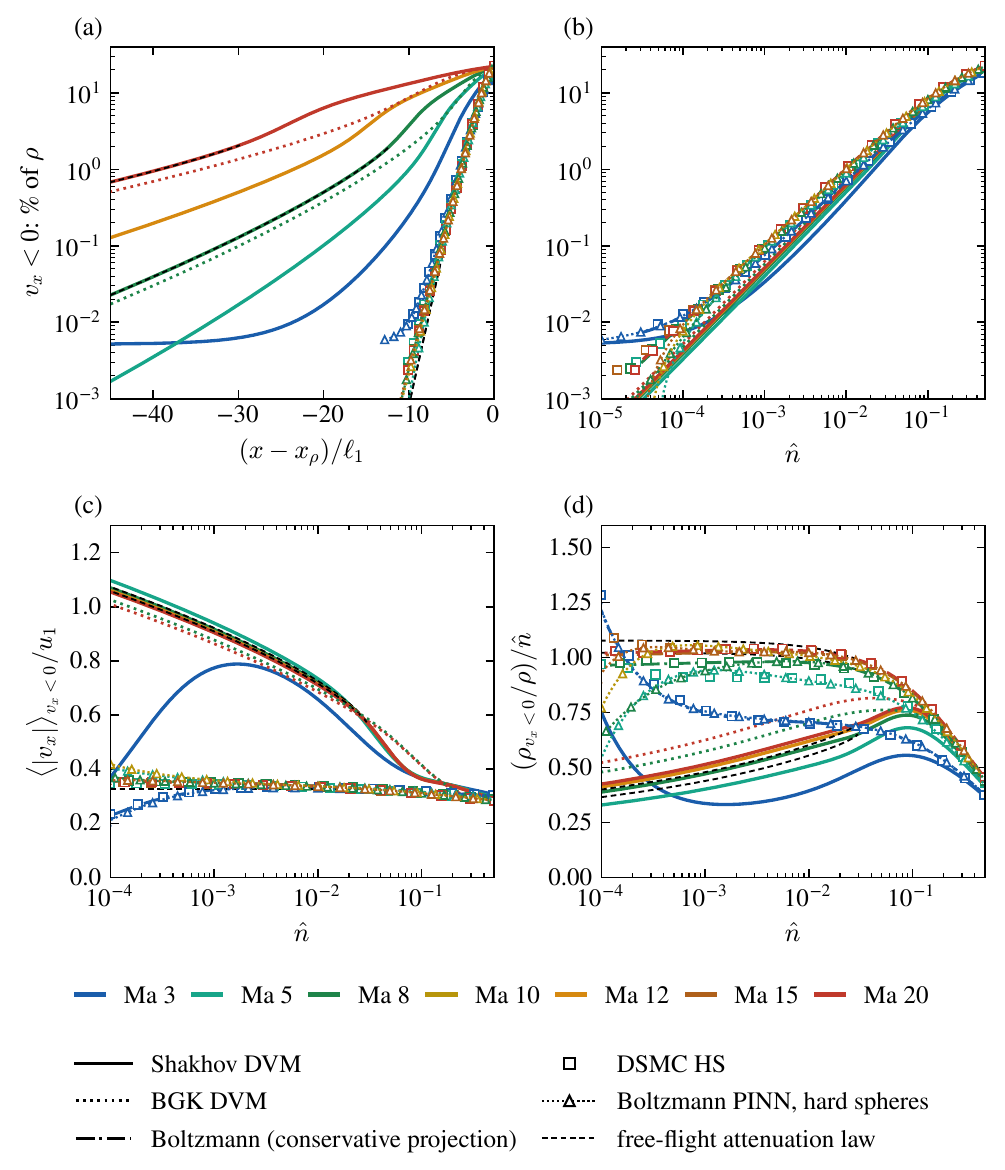}
\caption{Returning molecules ($v<0$). (\textit{a}) Share of the local density against distance from the density midpoint; (\textit{b}) the same against the normalised density $\nh$; (\textit{c}) mean speed of the returning molecules; (\textit{d}) returning fraction divided by $\nh$. Colours give the Mach number. Solid lines: Shakhov DVM ($\Ma=3,5,8,12,20$); dotted: BGK DVM ($\Ma=8,20$); dash-dotted: projection solution ($\Ma=3,8,15,20$); squares: DSMC for hard spheres (HS; $\Ma=3,5,8,15,20$; points more than three standard errors above zero); triangles: PINN solution ($\Ma=3,5,8,10,15$). Thin black dashed lines, for the Shakhov and projection solutions at $\Ma=8$ and $20$: in (\textit{a},\textit{c}) the attenuation laws of \S\,\ref{sec:twolaws}, started from each solution at $\nh=0.03$; in (\textit{d}) relation (\ref{eq:fraction}).}
\label{fig:fraction}
\end{figure}

Figure~\ref{fig:fraction} gives the returning fraction for all solutions of table~\ref{tab:solutions}, and table~\ref{tab:returning} lists values at three positions. Against distance (figure~\ref{fig:fraction}\textit{a}) the two molecular models differ strongly. For the relaxation models the returning molecules reach further upstream as the Mach number grows: at $\Ma=20$ the fraction is still about $1\,\%$ at $40\,\lone$ ahead of the midpoint. For hard spheres all Mach numbers fall on one steep line, which drops by a factor of ten within about $2\,\lone$. Against the normalised density (figure~\ref{fig:fraction}\textit{b}) all solutions lie within a factor of about two of each other at every Mach number from 5 to 20, and the hard-sphere gas has the larger returning fraction. At $\nh=10^{-3}$ it is $0.10\,\%$ for hard spheres and $0.05\,\%$ for the Shakhov model.

The three hard-sphere solutions agree with each other. Their returning fractions agree within $5\,\%$ for $\nh\ge10^{-3}$ (table~\ref{tab:returning}). Below $\nh=3\times10^{-4}$ the PINN solution at Mach numbers of 5 and 8 falls below the other two, which marks the limit of its accuracy far upstream. At $\Ma=3$ the upstream Maxwellian itself has $5.4\times10^{-5}$ of its molecules at $v<0$, and this sets a floor below $\nh=10^{-4}$.

\begin{table}
\begin{center}
\def~{\hphantom{0}}
\begin{tabular}{lcccc}
\toprule
Solution & $\Ma$ & $\varepsilon/\rho$ (\%) & $a_1/u_1$ & $K$ \\
\midrule
Shakhov DVM & ~3 & 0.034 / 0.39 / 5.5 & 0.77 / 0.66 / 0.37 & 3.95 / 3.03 / 1.45 \\
Shakhov DVM & ~8 & 0.047 / 0.59 / 7.4 & 0.92 / 0.72 / 0.37 & 4.13 / 2.96 / 1.32 \\
Shakhov DVM & 20 & 0.051 / 0.64 / 7.7 & 0.90 / 0.71 / 0.36 & 4.00 / 2.87 / 1.29 \\
BGK DVM & 20 & 0.062 / 0.76 / 7.9 & 0.86 / 0.69 / 0.41 & 3.73 / 2.71 / 1.45 \\[3pt]
DSMC, hard spheres & ~3 & 0.076 / 0.70 / 6.1 & 0.33 / 0.33 / 0.32 & 1.27 / 1.29 / 1.21 \\
DSMC, hard spheres & ~8 & 0.098 / 0.97 / 8.0 & 0.35 / 0.34 / 0.31 & 1.26 / 1.20 / 1.09 \\
DSMC, hard spheres & 20 & 0.103 / 1.03 / 8.5 & 0.35 / 0.33 / 0.31 & 1.23 / 1.17 / 1.05 \\
Projection solution & 20 & 0.103 / 1.03 / 8.5 & 0.35 / 0.34 / 0.31 & 1.24 / 1.17 / 1.06 \\
PINN solution & 15 & 0.103 / 1.02 / 8.4 & 0.35 / 0.34 / 0.31 & 1.24 / 1.18 / 1.06 \\
\bottomrule
\end{tabular}
\caption{Returning molecules at $\nh=10^{-3}$ / $10^{-2}$ / $0.1$ on the upstream side: share of the local density, mean speed $a_1$ and the factor $K$ of (\ref{eq:K}).}
\label{tab:returning}
\end{center}
\end{table}

\subsection{Two collision models}
\label{sec:twolaws}

The difference between panels (\textit{a}) and (\textit{b}) of figure~\ref{fig:fraction} originates in the collision model.

In the relaxation models a collision replaces the molecule by one drawn from the target distribution, which in the precursor is cold and moves with about $u_1$. A collision therefore removes the molecule from the returning group. Because the collision frequency $1/\tau$ does not depend on speed, a returning molecule of speed $w=|v|$ that travels from $x'$ to $x$ survives with probability $\exp(-L/w)$, where $L=\int_x^{x'}\dd x''/\tau$. By analogy with radiative transfer we call $L$ the optical depth. Fast molecules fly further. If the returning molecules start as the $v<0$ part of the downstream Maxwellian, their density at depth $L$ is
\begin{equation}
\varepsilon(L)\propto\int_0^\infty\exp\left[-\frac{(w+u_2)^2}{2\theta_2}-\frac{L}{w}\right]\dd w .
\end{equation}
The exponent is largest at the speed $w_*$ that solves $w_*^2(w_*+u_2)=L\theta_2$, and for $w_*\gg u_2$ Laplace's method gives
\begin{equation}
\ln\varepsilon\simeq-\tfrac32\left(L^2/\theta_2\right)^{1/3}.
\label{eq:stretched}
\end{equation}
A decay of this stretched-exponential form is typical of a group that is attenuated at a speed-independent collision frequency \citep[cf.][]{Narasimha1968}; for relaxation-model shocks it was verified in \citet{RoohiGaussian2026}. The surviving speed grows with depth as $(L\theta_2)^{1/3}$. At a given attenuation $L\propto\sqrt{\theta_2}$, and since $\theta_2\propto\Ma^2$ in a strong shock, the reach of the returning molecules grows in proportion to $\Ma$. Both features are seen in the data. The mean returning speed of the Shakhov solutions rises from $0.37\,u_1$ at $\nh=0.1$ to $0.9\,u_1$ at $\nh=10^{-3}$ (figure~\ref{fig:fraction}\textit{c}). The dashed lines in figure~\ref{fig:fraction}(\textit{a},\textit{c}) apply the factor $\exp(-L/w)$ to the returning distribution of the solution at $\nh=0.03$; they follow the Shakhov curves over two decades of the returning fraction.

For hard spheres a returning molecule of speed $w$ meets the beam, of number density $n\simeq n_1$ and velocity $u\simeq u_1$, with relative speed $u+w$. Its collision rate $n\pi d^2(u+w)$ grows with its speed, and its number of collisions per unit length, $n\pi d^2(1+u/w)$, varies only by a factor of two between $w=u/3$ and $w=u$, whereas the corresponding number for the relaxation model, $1/(\tau w)$, varies by a factor of three. A collision also does not simply remove the molecule. The two partners leave with velocities that are isotropic about the centre of mass, which moves with $(u-w)/2$, and on average $2w/(u+w)$ of them still have $v<0$. The net loss per unit length is thus
\begin{equation}
\frac{1}{\varepsilon}\frac{\dd\varepsilon}{\dd x}\simeq n\pi d^2\left(\frac{u}{w}-1\right)=\frac{1}{\sqrt2\,\lamone}\left(\frac{u_1}{w}-1\right),
\label{eq:hsloss}
\end{equation}
where $x$ increases downstream and the returning molecules travel towards smaller $x$. With the observed mean speed $w=0.33\,u_1$ the returning fraction falls by a factor $\mathrm{e}$ in $\sqrt2\,\lamone\,w/(u_1-w)=0.7\,\lamone=0.9\,\lone$, at every Mach number. The hard-sphere data in figure~\ref{fig:fraction}(\textit{a}) have an e-folding length of $0.8\,\lamone$. Because the returning group is renewed by collision products, its speed distribution is set by the collisions and not by the source: the mean speed stays between $0.31$ and $0.35\,u_1$ for $10^{-3}\le\nh\le0.1$ at all Mach numbers from 5 to 20 (figure~\ref{fig:fraction}\textit{c}).

\subsection{A balance between returning molecules and density rise}
\label{sec:balance}

Why do the curves nearly coincide when they are plotted against $\nh$? The fluxes of mass, momentum and energy are the same at every $x$. Far ahead of the shock we split the gas into the returning molecules and a forward part, and we describe the forward part as a Maxwellian whose density, velocity and temperature differ slightly from the upstream state. Let $a_1$, $a_2$ and $a_3$ denote the means of $|v|$, $v^2$ and $|v|(v^2+r^2)/2$ over the returning molecules. These molecules carry the mass flux $-\varepsilon a_1$, the momentum flux $\varepsilon a_2$ and the energy flux $-\varepsilon a_3$. The forward gas must compensate these. In the units of \S\,\ref{sec:units}, the three linearised flux balances give for the density of the forward gas the rise $K\varepsilon$, with
\begin{equation}
K=\frac{2a_3+a_1(7u_1^2-5)+5u_1a_2}{u_1(3u_1^2-5)},
\label{eq:K}
\end{equation}
which for $u_1^2\gg1$ is $K\simeq\tfrac73 a_1/u_1+\tfrac53 a_2/u_1^2+\tfrac23 a_3/u_1^3$. The returning molecules add their own density, so that
\begin{equation}
\rho-\rho_1=(1+K)\,\varepsilon,\qquad\text{or}\qquad
\frac{\varepsilon}{\rho}=\frac{(\rho_2-\rho_1)\,\nh}{(1+K)\rho}.
\label{eq:fraction}
\end{equation}
In this approximation the density rise is proportional to the number of returning molecules, with a factor that depends only on their velocities in units of $u_1$. In a strong shock $u_2/u_1$ and $\sqrt{\theta_2}/u_1$ tend to constants, so for one collision model $K$ does not depend on the Mach number, and the returning fraction becomes a function of $\nh$ alone.

Between collision models $K$ differs through the speeds of \S\,\ref{sec:twolaws}. A fast returning molecule deposits more momentum and energy in the beam and raises the density more. The relaxation models select fast molecules, so $K$ rises from $1.3$ at $\nh=0.1$ to $4$ at $\nh=10^{-3}$, whereas the slow hard-sphere molecules give $K=1.05$--$1.29$ (table~\ref{tab:returning}). The relaxation models thus need fewer returning molecules for the same density rise. At $\nh=10^{-3}$ and $\Ma=8$ the factor $1+K$ is $5.1$ for the Shakhov model and $2.3$ for hard spheres, a ratio of $2.3$; the measured returning fractions differ by a factor of $2.1$. This explains why hard spheres lie below the relaxation models against distance but above them against $\nh$.

Relation (\ref{eq:fraction}) is a leading-order estimate, because the forward gas is not exactly Maxwellian. With the measured $K$ of each solution, $(1+K)\varepsilon$ is $75$ to $87\,\%$ of the actual density rise for the Shakhov model and for hard spheres at $\nh=10^{-3}$, $10^{-2}$ and $0.1$, and $84$ to $100\,\%$ for BGK. The dashed lines of figure~\ref{fig:fraction}(\textit{d}) are relation (\ref{eq:fraction}) with the ratio of $(1+K)\varepsilon$ to $\rho-\rho_1$ held at its value at $\nh=0.03$; they follow the data within about $10\,\%$ down to $\nh=10^{-3}$.

The missing part is carried by the forward gas itself. Let $\sigma_f$ and $q_f$ be the stress and heat flux (\ref{eq:moments}) of the molecules with $v>0$, taken about their own mean velocity. Kept in the linearised balances, they add to the momentum and energy fluxes of the returning molecules, and
\begin{equation}
\rho-\rho_1=(1+K)\,\varepsilon+\frac{3u_1\sigma_f-2q_f}{u_1(3u_1^2-5)}\simeq(1+K)\,\varepsilon+\frac{\sigma_f}{u_1^2}-\frac{2q_f}{3u_1^3}.
\label{eq:fractionf}
\end{equation}
In every solution of table~\ref{tab:returning} the forward gas has $\sigma_f>0$ and $q_f<0$, and with their measured values (\ref{eq:fractionf}) gives $98$ to $102\,\%$ of the density rise at $\nh=10^{-3}$ and $10^{-2}$; the heat flux contributes about twice as much as the stress. The two collision models produce these moments differently. For hard spheres at $\Ma\ge8$ they are carried by slow collision products with $0<v<u_f/2$, which fill the band between the beam and the returning group (figure~\ref{fig:returningf}). In the Shakhov solutions this band is empty, and $\sigma_f$ and $q_f$ belong to the beam itself, which relaxes towards a target that contains the heat flux $(1-\Pra)q$. The BGK target is Maxwellian, its forward gas carries at most $2\,\%$ of $\sigma$ and $q$ for $\nh\le10^{-2}$, and (\ref{eq:fraction}) alone is accurate there. At $\nh=0.1$ the forward gas is no longer close to the upstream state, and (\ref{eq:fractionf}) gives $89$ to $92\,\%$; the remainder is the error of the linearisation, since the exact flux balances with the same measured moments close to $100\,\%$.

\subsection{What the returning molecules carry}
\label{sec:carry}

\begin{figure}
\centering
\includegraphics[width=0.92\textwidth]{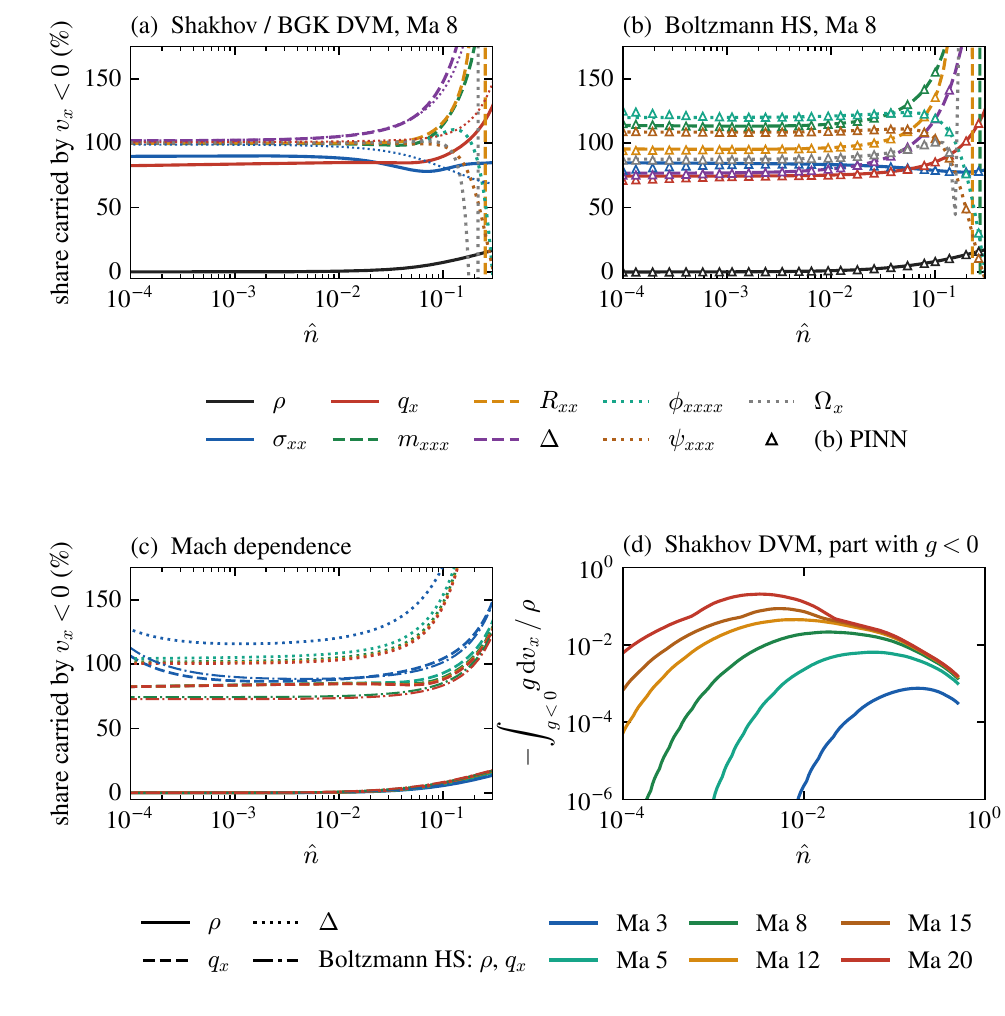}
\caption{What the returning molecules carry. (\textit{a}) Share of each moment carried by molecules with $v<0$ at $\Ma=8$ for the Shakhov DVM (line styles as in the legend) and, for $\sigma$, $q$ and $\Delta$ only, the BGK DVM (thin dotted lines in the colours of these moments). (\textit{b}) The same for hard spheres (HS): projection solution (lines) and PINN solution (triangles). (\textit{c}) Shares of $\rho$, $q$ and $\Delta$ for the Shakhov model at $\Ma=3$--$20$ and of $\rho$ and $q$ for the projection solution (dash-dotted). (\textit{d}) Negative part of the reduced Shakhov distribution, $-\int_{g<0}g\,\dd v/\rho$.}
\label{fig:shares}
\end{figure}

All moments in (\ref{eq:moments}) are linear in $f$, so the part carried by the returning molecules is the integral over $v<0$ divided by the full integral. Figure~\ref{fig:shares}(\textit{a},\textit{b}) shows these shares at $\Ma=8$. At $\nh=10^{-3}$ the returning molecules are $0.05\,\%$ of the Shakhov gas, and they carry $84$--$91\,\%$ of $\sigma$ and $q$ and $99$--$102\,\%$ of $m$, $R$, $\Delta$, $\phi$, $\psi$ and $\Omega$. A share above $100\,\%$ means that the forward gas contributes with the opposite sign. For hard spheres the shares are $75$--$85\,\%$ for $\sigma$ and $q$ and $80$--$120\,\%$ for the higher moments, and the projection and PINN solutions agree within a few per cent. The shares change little with Mach number from 5 to 20 (figure~\ref{fig:shares}\textit{c}).

Two facts explain these numbers. A moment of degree $k$ weights the distribution by $|c|^k$, and a returning molecule has $|c|=u+w$, between $1.3$ and $2$ times $u_1$, whereas a beam molecule has $|c|$ of order $\sqrt{\theta_1}$. In addition the non-equilibrium moments vanish for a Maxwellian, so the nearly Maxwellian forward gas contributes only through its small distortion. In the precursor the stress, the heat flux and all higher moments are therefore properties of the returning molecules. They are not driven by local gradients of the forward gas.

\begin{figure}
\centering
\includegraphics[width=0.92\textwidth]{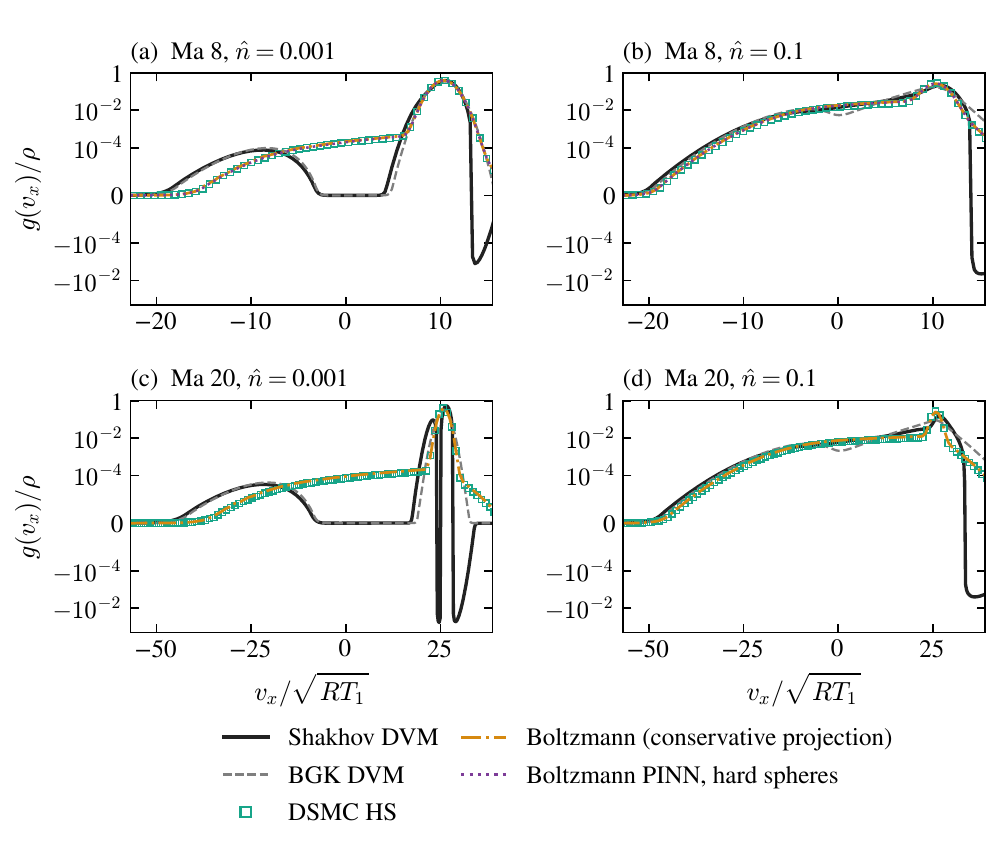}
\caption{Reduced distribution $g/\rho$ in the precursor at $\nh=10^{-3}$ and $0.1$ for $\Ma=8$ and $20$. The vertical axis is linear between $\pm10^{-6}$ and logarithmic outside, so that negative values are visible. Black: Shakhov DVM; grey dashed: BGK DVM; squares: DSMC for hard spheres (HS); orange dash-dotted: projection solution; purple dotted: PINN solution ($\Ma=8$ only). The three hard-sphere solutions coincide within the line width.}
\label{fig:returningf}
\end{figure}

The reduced distributions in figure~\ref{fig:returningf} show the returning group directly, and with it two properties of the relaxation models. First, the BGK and Shakhov distributions have an empty band between the returning group and the beam at $\nh=10^{-3}$. Slow returning molecules are absorbed within a distance $w\tau$, and collisions return them to the cold target, so nothing fills the band. In the hard-sphere gas the collisions of fast returning molecules with the beam fill it. Second, the Shakhov distribution is negative on the fast side of the beam (at $\Ma=20$ also on its slow side), where the factor in (\ref{eq:shakhov}) changes sign because $q$ is large and $T$ small. The negative part amounts to $2\,\%$ of the density at $\Ma=8$ and $21\,\%$ at $\Ma=20$ (figure~\ref{fig:shares}\textit{d}); the BGK distribution is positive. At high Mach numbers the Shakhov solution is therefore a reference for moment equations derived from the same model, not a physical distribution. Its negative part does not affect the returning fraction, but it enters every moment of the solution in the precursor and reappears in \S\,\ref{sec:fdist}.

\section{Moment equations and their gradient closures}
\label{sec:moments}

\subsection{Equations}
\label{sec:equations}

The moment equations are derived for the relaxation model (\ref{eq:relax}) itself, so that they and the DVM reference share one collision term and one viscosity law. Any difference between the two is then an error of the closure. The three conservation laws integrate to
\begin{equation}
\rho u=\rho_1u_1,\qquad \rho u^2+p+\sigma=\rho_1u_1^2+p_1,\qquad
\rho u\left(\tfrac12u^2+\tfrac52\theta\right)+\sigma u+q=\rho_1u_1\left(\tfrac12u_1^2+\tfrac52\theta_1\right),
\label{eq:conservation}
\end{equation}
which give $\rho$, $T$ and $q$ once $u$ and $\sigma$ are known.

Let $A=\avg{\Psi_A}$ be one of the moments (\ref{eq:moments}). Its weight $\Psi_A(c,r,\theta)$ depends on $x$ through $u$ and $\theta$. Multiplying (\ref{eq:relax}) by $\Psi_A$ and integrating over the velocity gives the exact relation
\begin{equation}
\frac{\dd}{\dd x}\avg{v\,\Psi_A}+\frac{\dd u}{\dd x}\Bigl\langle v\,\frac{\partial\Psi_A}{\partial c}\Bigr\rangle-\frac{\dd\theta}{\dd x}\Bigl\langle v\,\frac{\partial\Psi_A}{\partial\theta}\Bigr\rangle=-\frac{\nu_A A}{\tau},
\label{eq:transport}
\end{equation}
with $\nu_A=\Pra$ for the heat flux and $\nu_A=1$ for all other moments, because the Shakhov target (\ref{eq:shakhov}) has the heat flux $(1-\Pra)q$ and contributes to none of the others. The averages on the left contain moments one degree higher than $A$. For the stress and the heat flux (\ref{eq:transport}) reads
\begin{subequations}
\label{eq:sigq}
\begin{align}
\frac{\dd}{\dd x}\left(u\sigma+m+\tfrac{8}{15}q\right)+\tfrac43\,(p+\sigma)\frac{\dd u}{\dd x}&=-\frac{\sigma}{\tau},\label{eq:sigma}\\
\frac{\dd}{\dd x}\left(uq+\tfrac12R+\tfrac16\Delta\right)+\left(\tfrac52p+\tfrac72\sigma\right)\frac{\dd\theta}{\dd x}+\theta\frac{\dd\sigma}{\dd x}-\frac{\sigma}{\rho}\frac{\dd(p+\sigma)}{\dd x}+\left(\tfrac{11}{5}q+m\right)\frac{\dd u}{\dd x}&=-\frac{\Pra\,q}{\tau}.\label{eq:q}
\end{align}
\end{subequations}
They contain $m$, $R$ and $\Delta$. In the same way the equations for $m$, $R$ and $\Delta$ contain $\phi$, $\psi$ and $\Omega$; they are written out in appendix~\ref{app:equations}.

Following \citet{StruchtrupTorrilhon2003}, a regularised closure obtains each closed moment from its own balance equation (\ref{eq:transport}), with the left-hand side evaluated for a reference distribution $G$ that is a known function of the transported moments:
\begin{equation}
A=-\tau\left[\frac{\dd}{\dd x}\avgG{v\,\Psi_A}+\frac{\dd u}{\dd x}\Bigl\langle v\,\frac{\partial\Psi_A}{\partial c}\Bigr\rangle_{\!G}-\frac{\dd\theta}{\dd x}\Bigl\langle v\,\frac{\partial\Psi_A}{\partial\theta}\Bigr\rangle_{\!G}\right].
\label{eq:closure}
\end{equation}
The closed moment is thus the product of the relaxation time and gradients of the transported moments; we call (\ref{eq:closure}) a gradient closure. With $G$ equal to Grad's 13-moment distribution and $A=m,R,\Delta$ this gives the R13 equations of the relaxation model,
\begin{subequations}
\label{eq:r13}
\begin{align}
m&=\tau\left[-\tfrac95\,p\,\frac{\dd}{\dd x}\frac{\sigma}{\rho}+\tfrac95\frac{\sigma}{\rho}\frac{\dd\sigma}{\dd x}-\tfrac{24}{25}\,q\,\frac{\dd u}{\dd x}\right],\\
R&=\tau\left[-\tfrac{56}{15}\,p\,\frac{\dd}{\dd x}\frac{q}{\rho}-\tfrac{56}{15}\,q\,\frac{\dd\theta}{\dd x}+\tfrac{56}{15}\frac{q}{\rho}\frac{\dd\sigma}{\dd x}+\frac{14}{3}\frac{\sigma}{\rho}\left(\frac{\dd q}{\dd x}+\sigma\frac{\dd u}{\dd x}\right)-\tfrac83\,\theta\sigma\frac{\dd u}{\dd x}\right],\\
\Delta&=\tau\left[-8\,p\,\frac{\dd}{\dd x}\frac{q}{\rho}-8\,\theta\sigma\frac{\dd u}{\dd x}+8\frac{q}{\rho}\frac{\dd\sigma}{\dd x}-20\,q\,\frac{\dd\theta}{\dd x}\right].\label{eq:r13Delta}
\end{align}
\end{subequations}
Their linear parts are those of \citet{StruchtrupTorrilhon2003} with the relaxation rates of Maxwell molecules replaced by $1/\tau$. With $G$ equal to Grad's 26-moment distribution and $A=\phi,\psi,\Omega$, (\ref{eq:closure}) gives R26 for the relaxation model. Its coefficients differ from those of \citet{GuEmerson2009}, who derived R26 for the Boltzmann collision term of Maxwell molecules. Our R26 solver agrees with a finite-element solver of the same equations, written independently for a separate study, to $10^{-4}$ of the range of each profile at Mach numbers of 2 and 3 (appendix~\ref{app:numerics}).

\subsection{The closures in the precursor}
\label{sec:apriori}

Relation (\ref{eq:transport}) is exact, so a closure can be tested a priori: we insert the DVM fields into (\ref{eq:closure}) and compare the result with the same moment of the DVM distribution. Evaluated with the DVM distribution itself, the two sides of (\ref{eq:transport}) agree to $10^{-3}$, which is the accuracy of the numerical differentiation.

\begin{figure}
\centering
\includegraphics[width=0.92\textwidth]{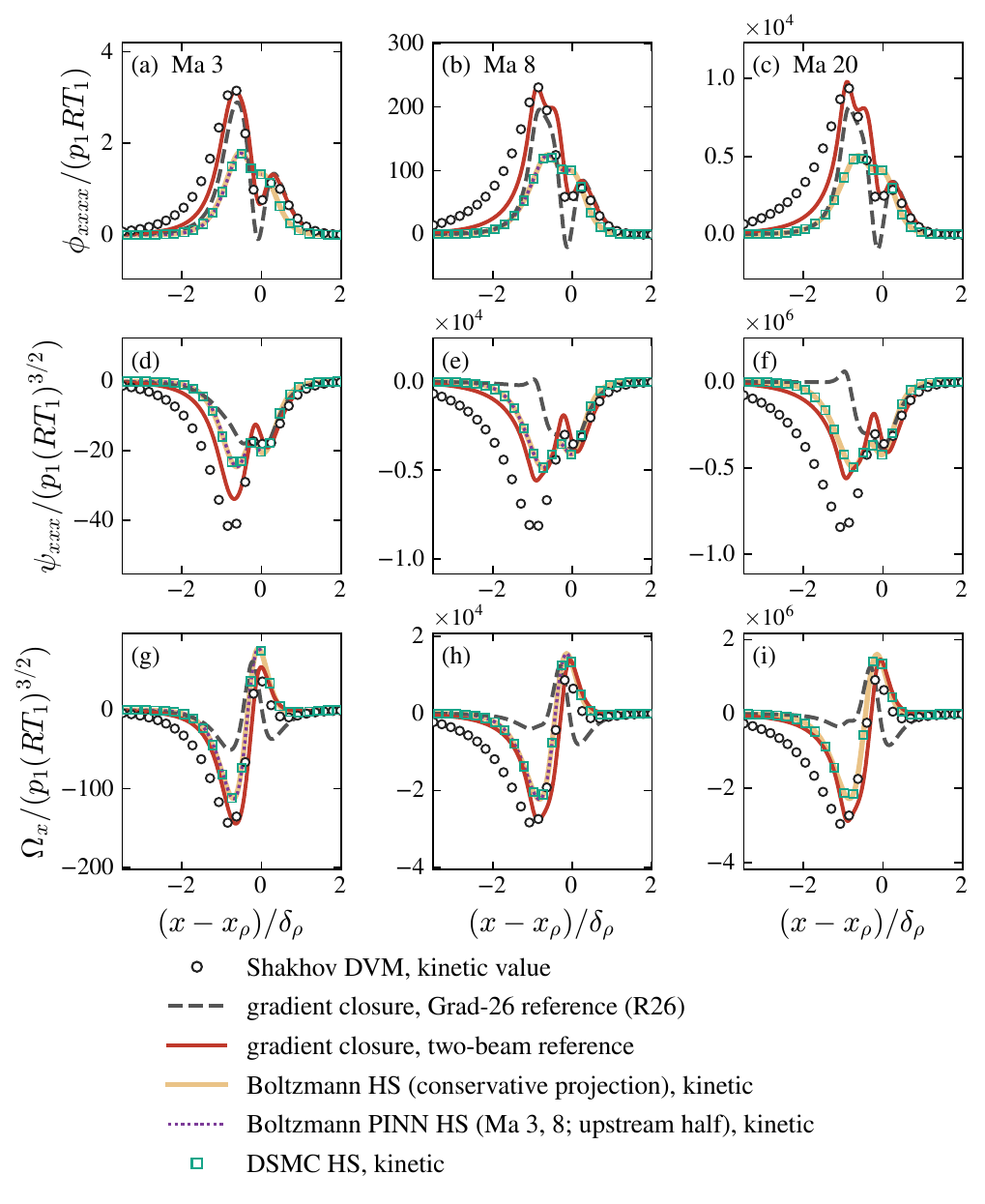}
\caption{The moments $\phi$, $\psi$ and $\Omega$ that R26 has to close, at $\Ma=3$, $8$ and $20$, against distance scaled with the density thickness of each solution. Circles: values of the Shakhov DVM distribution. Dashed grey: closure (\ref{eq:closure}) about Grad's 26-moment distribution (R26), evaluated with the DVM fields. Red: the same closure about the two-beam distribution of \S\,\ref{sec:twobeam}. Thick light orange, dotted purple and squares: values of the hard-sphere (HS) distributions (projection solution; PINN solution at $\Ma=3$ and $8$, upstream half only; DSMC, squares), shown for comparison; the closures are not evaluated for hard spheres.}
\label{fig:apriori}
\end{figure}

Figure~\ref{fig:apriori} shows this test for $\phi$, $\psi$ and $\Omega$. Around the density midpoint the R26 closure has the size of the kinetic moments. Ahead of it the closure is far too small, and for $\psi$ and $\Omega$ it has the wrong sign over part of the upstream half. The R13 closures of $m$, $R$ and $\Delta$ behave in the same way. At Mach numbers of 5 and above, for both relaxation models, every closed moment of R13 and of R26 is less than a fifth of its kinetic value at $\nh=10^{-2}$, and those of R13 are less than a fifteenth at $\nh=10^{-3}$. The closures are within $25\,\%$ of the kinetic values only for $\nh$ above $0.05$ to $0.085$.

The error also has the wrong trend. In the kinetic solutions $m$, $R$ and $\Delta$ decay in the precursor in proportion to $\nh^{0.93}$--$\nh^{0.97}$, as expected if they are carried by molecules whose number is proportional to $\nh$ (\S\,\ref{sec:balance}). The R13 values of $m$ and $\Delta$ decay like $\nh^{1.1}$ at $\Ma=2$ and like $\nh^{1.75}$ at $\Ma=50$ (BGK). The gradient closure thus ends the precursor too early, and increasingly so as the Mach number grows. The consequence for the transported moments is large. Over $10^{-4}\le\nh\le0.1$ the error that the closure introduces in (\ref{eq:sigq}) is $0.4$--$1.1$ times the collision term on the right-hand side of the stress equation and $1.1$--$2.5$ times that of the heat-flux equation.

This is what \S\,\ref{sec:carry} leads one to expect. Expression (\ref{eq:closure}) builds the closed moment from local gradients of a distribution that is a polynomial times the local Maxwellian. In the precursor the moment is carried instead by molecules that are $u+w$ away from the mean velocity in a gas whose thermal speed is $\sqrt{\theta_1}$, and whose number is set by conditions inside the shock. No polynomial correction of the cold Maxwellian places molecules there; this is the divergence found by \citet{Holway1964}.

\subsection{Solutions of R13 and R26 without a kinetic closure}
\label{sec:plain}

The shock profiles of the equations confirm the test. For the Shakhov model at $\Ma=3$, at the position where the DVM has $\nh=10^{-2}$, R13 gives $11\,\%$ of the DVM temperature rise and heat flux; at $\nh=10^{-3}$ it gives less than $1\,\%$. The profile has almost no precursor. At $\Ma=8$ the R13 profile forms a steep front $13\,\lone$ ahead of the midpoint. The largest density gradient in this front grows from $0.084$ to $0.127$ and $0.199$ as the grid spacing is halved twice, so the solution is not grid-converged, and ahead of the front the gas is undisturbed. At Mach numbers of 10 and above we could not obtain a steady R13 solution with Newton's method, even when the iteration was started from the moments of the DVM solution. R26 does not improve on this. At $\Ma=3$ its density thickness is $3.83\,\lone$ against $5.76\,\lone$ for the DVM, and its errors in $T$, $\sigma$ and $q$ exceed those of R13. Above a Mach number of about 5 we obtained no steady R26 solution. These statements concern the equations of the relaxation model with $\mu\propto T$ and a Newton iteration on the steady problem. They do not contradict the R13 profiles that \citet{Timokhin2017} obtained up to a Mach number of 10 with other variants of the equations. For Maxwell molecules our solver reproduces their R13 profiles at Mach numbers of 2 and 4, and at 8 except for a steeper upstream front (appendix~\ref{app:numerics}, figure~\ref{fig:timokhin}).

These difficulties all lie in the precursor. We tested this by adding to the R13 and R26 equations, only where $\nh<0.1$, the difference between the kinetic and the closed moments of the DVM solution. With this exact closure in the precursor, R13 has solutions at Mach numbers from 8 to 20 on all grids. Between the two finest grids they differ by $0.1\,\%$ of the range of each profile, and only the largest density gradient, in a narrow feature at the end of the corrected region, still changes by $5$--$7\,\%$. The closure of the returning molecules is therefore what prevented steady solutions of R13. For R26 the same test removes the upstream difficulty but leaves a jump at the centre of the shock at $\Ma=5$ and $8$ and gives no solution at $\Ma=12$ and $20$; R26 needs a better closure inside the shock as well, which is the subject of \S\,\ref{sec:r26}.

\section{A kinetic-precursor closure}
\label{sec:kp}

\subsection{Construction}
\label{sec:construction}

The returning molecules cannot be obtained from local gradients, but they are easy to compute. For $v<0$ the relaxation model (\ref{eq:relax}) is integrated along the characteristic from the downstream end $x_d$ of the domain,
\begin{equation}
f(x,v)=f_2(v)\,\mathrm{e}^{-s(x,x_d)/|v|}+\int_x^{x_d}f^{*}(x',v)\,\mathrm{e}^{-s(x,x')/|v|}\,\frac{\dd x'}{\tau(x')\,|v|},
\label{eq:integral}
\end{equation}
where $f_2$ is the downstream Maxwellian and $s(x,x')=\int_x^{x'}\dd x''/\tau$ is the optical depth between $x$ and $x'$. The target $f^{*}$ depends only on $\rho$, $u$, $T$ and $q$, which every moment system provides. \citet{LiepmannNarasimhaChahine1962} used this integral form to compute the whole distribution function from given fields. We use it only for the returning molecules and only as a closure. Schemes that couple a full kinetic solution to macroscopic equations in order to accelerate convergence \citep{SuZhuWu2020} are related in technique.

The closure has three steps.

\textit{(i) Returning population.} Equation (\ref{eq:integral}) is evaluated for the reduced distributions $g$, $k$ and $l$ at $N_r$ Gauss--Legendre velocities $v_j$ in the interval $[u_2-8.5\sqrt{\theta_2},\,v_c]$, with $v_c=\min(0,u_1-4\sqrt{\theta_1})$. For $\Ma\ge3.1$ the cut is $v_c=0$. The moments of the returning molecules follow by quadrature. The part of the local Maxwellian that lies below $v_c$ is subtracted in closed form, to avoid counting twice the molecules that the distribution of step (ii) places there.

\textit{(ii) Remainder.} The transported moments minus those of the returning molecules define the density, velocity, temperature and higher moments of the rest of the gas. In the precursor this remainder is nearly Maxwellian. We represent it by a Grad distribution about its own mean velocity and temperature: the 13-moment distribution for R13, and for R26 the 26-moment distribution that also carries the remainder of $m$, $R$ and $\Delta$. The closure is then consistent with every transported moment.

\textit{(iii) Blending.} The moments $A_{KP}$ of the returning population plus the remainder replace the gradient closure $A_G$ of (\ref{eq:closure}) in the precursor only,
\begin{equation}
A=A_G+\chi(\nh)\,\beta\,(A_{KP}-A_G),\qquad A=m,R,\Delta\ \ (\text{R13})\quad\text{or}\quad A=\phi,\psi,\Omega\ \ (\text{R26}).
\label{eq:blend}
\end{equation}
The weight $\chi$ is one for $\nh\lesssim0.1$ and zero for $\nh\gtrsim0.3$, and the factor $\beta$ switches the correction off where the remainder would not be realisable; both are given in appendix~\ref{app:numerics}.

Inside the shock the remainder is far from a Maxwellian and the moments $A_{KP}$ are wrong by factors of two to three, which is why the blending is needed. No coefficient of the closure is fitted. Three choices were made with the DVM solution in view: the limits $0.1$ and $0.3$ of the blending, which come from a priori tests on the DVM fields; the shape of $\chi$ within these limits (appendix~\ref{app:numerics}); and the omission of one term of the R13 closure (\S\,\ref{sec:coupled}).

Tested a priori on the DVM fields (\S\,\ref{sec:apriori}) with the 13-moment remainder, this closure with $N_r=8$ gives all six closed moments with a median error of $1$--$2\,\%$ over $10^{-4}\le\nh\le0.1$ at Mach numbers from 5 to 50, for both relaxation models, and $16$ velocities remove most of this error. When the fields ahead of $\nh=0.02$ are replaced by the upstream state, the result changes by only $2$--$4\,\%$, because the returning molecules are emitted in the rear half of the shock. The closure can therefore create a precursor in a moment solution that does not yet have one.

In one dimension the closure does not save work compared with a discrete-velocity solution. Its purpose here is to establish what the moment equations lack. Two of its properties matter for other flows: the number of velocities does not grow with the Mach number, and the cold beam need not be resolved in velocity space. The DVM solutions of this paper use between $132$ and $764$ velocities, increasing with the Mach number.

\subsection{Coupled equations}
\label{sec:coupled}

The moment equations and the $3N_r$ equations (\ref{eq:integral}) for $g_j$, $k_j$ and $l_j$ form one nonlinear system. We discretise the moment equations with second-order central differences on a uniform grid of $N$ intervals and (\ref{eq:integral}) with an exponential update that is exact for a target varying linearly within a cell. The system is solved by Newton's method with a Jacobian obtained by automatic differentiation, until the residual has fallen by nine orders of magnitude. The domain is that of the DVM solution. Details and the tests of the solver are in appendix~\ref{app:numerics}.

The model that we call R13 + KP consists of (\ref{eq:conservation}), (\ref{eq:sigq}), (\ref{eq:r13}), (\ref{eq:integral}) and (\ref{eq:blend}) with $N_r=16$. It has one deviation from (\ref{eq:r13}): the term $-8\theta\sigma\,\dd u/\dd x$ is omitted from the gradient closure (\ref{eq:r13Delta}) of $\Delta$. With all terms retained, the density gradient has a spurious narrow maximum where the blending ends. It exceeds the gradient at the midpoint by $27\,\%$ at $\Ma=8$ and $36\,\%$ at $\Ma=20$ and still changes by $4$--$6\,\%$ between the two finest grids. Tests in which single terms of (\ref{eq:r13}) were removed showed that this term contributes most to the maximum among those that can be removed without losing the solution. Without it the maximum is $8\,\%$ and $13\,\%$ above the midpoint value and changes by $1.1$--$1.8\,\%$. The differences from the DVM over the central part of the shock increase by $6$--$8\,\%$ of their value for the density and the stress and by $30\,\%$ for the heat flux. This omission is a limitation of the model: it is a choice made from the computed profiles and not a consequence of the kinetic equation, and the grid convergence reported below depends on it.

\subsection{Shock profiles of R13 with the kinetic-precursor closure}
\label{sec:r13kp}

R13 + KP has solutions at all Mach numbers tested, from 3 to 20, on grids of $8000$, $16\,000$ and $32\,000$ intervals. The profiles on the two finest grids differ by less than $0.01\,\%$ of their range, and the largest density gradient changes by less than $2\,\%$ (table~\ref{tab:grid}). The front that prevents grid convergence of R13 at $\Ma=8$ (\S\,\ref{sec:plain}) is absent.

\begin{figure}
\centering
\includegraphics[width=0.92\textwidth]{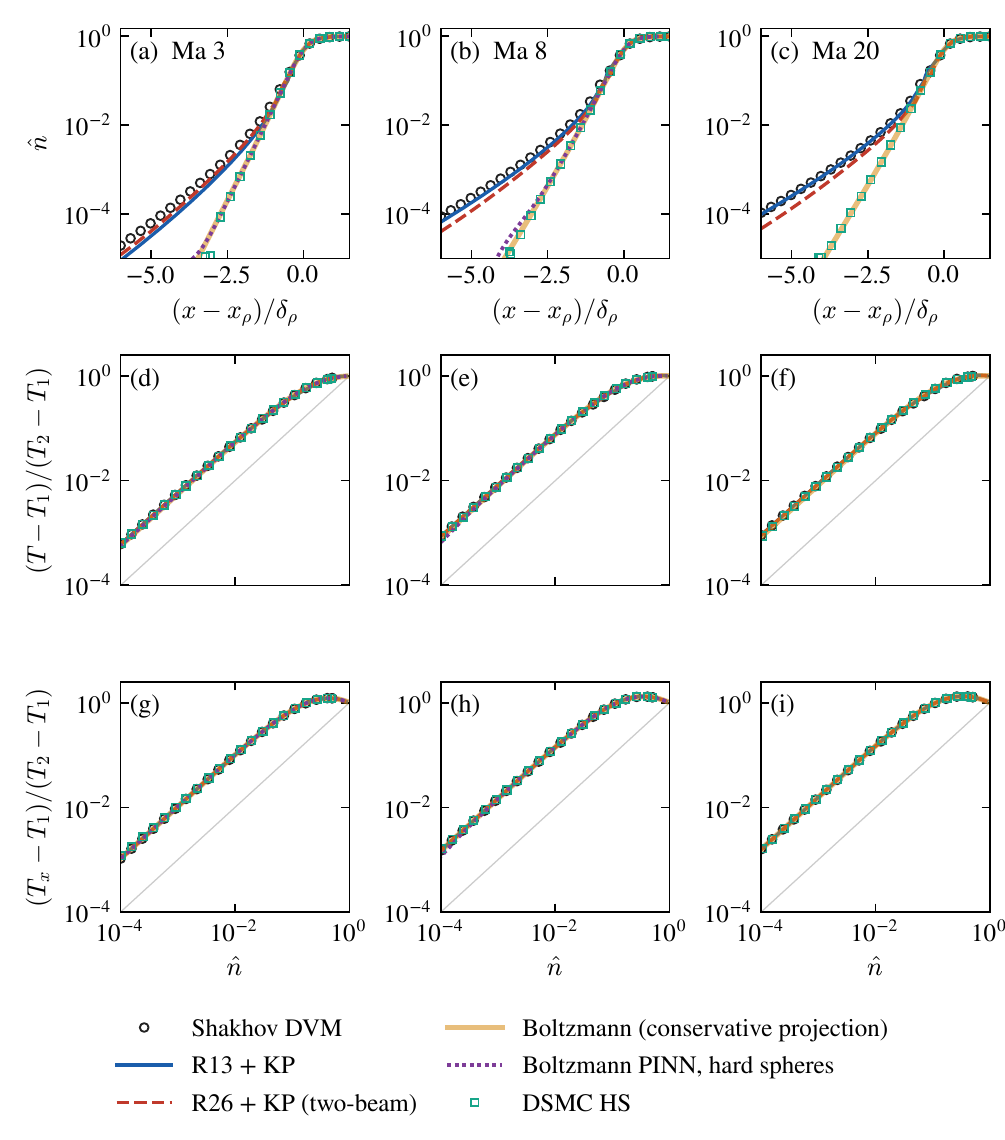}
\caption{Density and temperature at $\Ma=3$, $8$ and $20$. (\textit{a}--\textit{c}) Normalised density against distance scaled with the density thickness of each solution. (\textit{d}--\textit{f}) Temperature rise and (\textit{g}--\textit{i}) rise of the temperature $T_x$ of the motion along $x$, against the normalised density; the thin grey line marks equality with $\nh$. Moment equations for the Shakhov model: R13 + KP (blue) and R26 + KP with the two-beam closure of \S\,\ref{sec:r26} (red dashed). Kinetic solutions: Shakhov DVM (circles) and, for hard spheres (HS), the projection solution (thick light orange), the PINN solution (dotted purple; $\Ma=3$ and $8$) and DSMC (squares).}
\label{fig:density}
\end{figure}

Figure~\ref{fig:density}(\textit{a}--\textit{c}) shows the density on a logarithmic scale. Each curve is scaled with its own density thickness, and the thickness of the moment solutions exceeds that of the DVM by a few per cent, which shifts their curves slightly. At the same physical positions the density rise of R13 + KP is within $1$--$4\,\%$ of that of the DVM from $\nh=10^{-2}$ down to $\nh=10^{-5}$ at all three Mach numbers. At the positions where the DVM has $\nh=10^{-2}$ and $10^{-3}$, the temperature rise and the heat flux of R13 + KP are within $0.4$--$3.4\,\%$ of the DVM values for all Mach numbers; with $N_r=8$ the largest difference is $4.7\,\%$. The R13 equations without the closure give $11\,\%$ of the DVM value at the first of these positions and almost nothing at the second (\S\,\ref{sec:plain}). The closure thus restores the precursor of the moment solution.

The lower panels of figure~\ref{fig:density} add to the picture of \S\,\ref{sec:balance}. Plotted against the normalised density, the temperature rises of the Shakhov and of the three hard-sphere solutions coincide over four decades, although the two gases differ by up to a factor of nine in thickness and in the reach of their returning molecules. The temperature of the motion along $x$ behaves in the same way. Both exceed $\nh$ by about a factor of ten in the precursor: the few returning molecules heat the gas much more than they compress it. That the relation between the two is almost independent of the collision model, although $K$ differs by a factor of three, is plausible from the balances that lead to (\ref{eq:K}). The temperature change per unit density change contains the ratio $(a_2+2u_1a_1)/K$, and the faster returning molecules of the relaxation models have both the larger momentum and the larger $K$. With the values of table~\ref{tab:returning} at $\nh=10^{-3}$ and $a_2\approx a_1^2$, this ratio is $0.65\,u_1^2$ for the Shakhov model and for hard spheres alike.

\begin{figure}
\centering
\includegraphics[height=0.86\textheight]{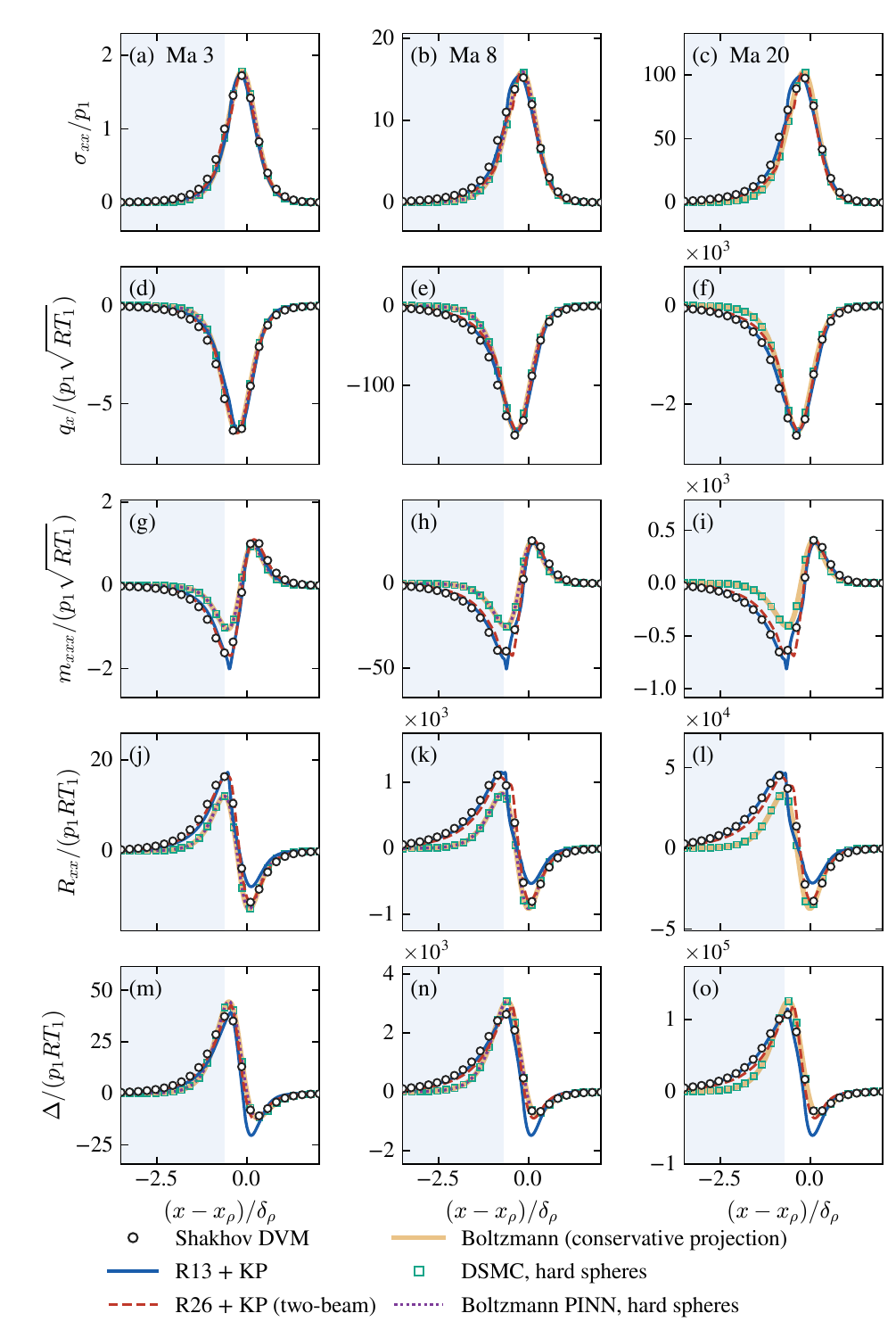}
\caption{Stress, heat flux and the moments $m$, $R$ and $\Delta$ at $\Ma=3$, $8$ and $20$ against distance scaled with the density thickness of each solution. Lines and symbols as in figure~\ref{fig:density}. In the shaded region the DVM solution has $\nh\le0.1$ and the kinetic-precursor closure has at least three quarters of its full weight.}
\label{fig:higher}
\end{figure}

Figure~\ref{fig:higher} shows the stress, the heat flux and the three moments that R13 closes. In the precursor (shaded) R13 + KP follows the Shakhov DVM in all five quantities. At the same distance in units of the density thickness, the hard-sphere values of $q$, $m$, $R$ and $\Delta$ are much smaller there, because the hard-sphere returning molecules are slower and do not reach as far. These curves show how strongly the precursor depends on the collision model; the moment equations are those of the Shakhov model and are to be compared with the Shakhov DVM. Behind the blending region the closure is the gradient closure (\ref{eq:r13}). There $m$ has a small kink where the blending ends. Just downstream of the midpoint $R$ is too small in magnitude and $\Delta$ overshoots the DVM value by about a factor of two.

\begin{figure}
\centering
\includegraphics[width=0.86\textwidth]{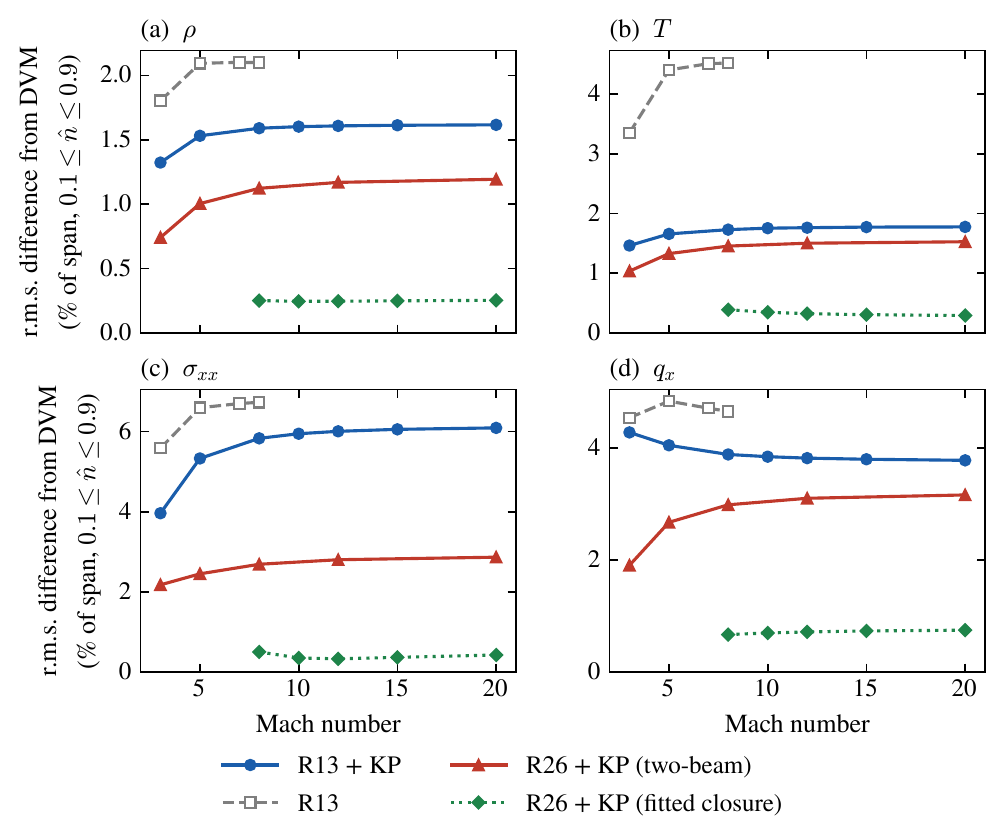}
\caption{Root-mean-square difference from the Shakhov DVM over the part of the shock with $0.1\le\nh\le0.9$, in per cent of the range of each quantity in the DVM solution: (\textit{a}) density, (\textit{b}) temperature, (\textit{c}) stress, (\textit{d}) heat flux. R13 + KP on $32\,000$ intervals; R13 without the kinetic closure on $8000$ intervals (no solution at $\Ma\ge10$; not grid-converged at $\Ma=8$); R26 + KP with the two-beam closure and with the fitted closure of \S\,\ref{sec:r26} on $8000$ intervals.}
\label{fig:error}
\end{figure}

Figure~\ref{fig:error} gives the differences from the DVM over the central part of the shock, $0.1\le\nh\le0.9$, where the kinetic-precursor closure has little or no weight. They are $1.3$--$1.6\,\%$ for the density, $1.5$--$1.8\,\%$ for the temperature, $4.0$--$6.1\,\%$ for the stress and $3.8$--$4.3\,\%$ for the heat flux, and they do not grow above $\Ma=8$. Compared with R13 without the closure the temperature error is lower by a factor of $2.5$ and the other three by $10$--$30\,\%$. The main gain inside the shock is therefore not accuracy but the existence of a grid-converged solution at every Mach number; the accuracy there remains that of the R13 closure. The density thickness of R13 + KP exceeds that of the DVM by $12\,\%$ at $\Ma=3$, $6\,\%$ at $\Ma=8$ and $2\,\%$ at $\Ma=20$.

\subsection{The distribution function}
\label{sec:fdist}

\begin{figure}
\centering
\includegraphics[width=0.95\textwidth]{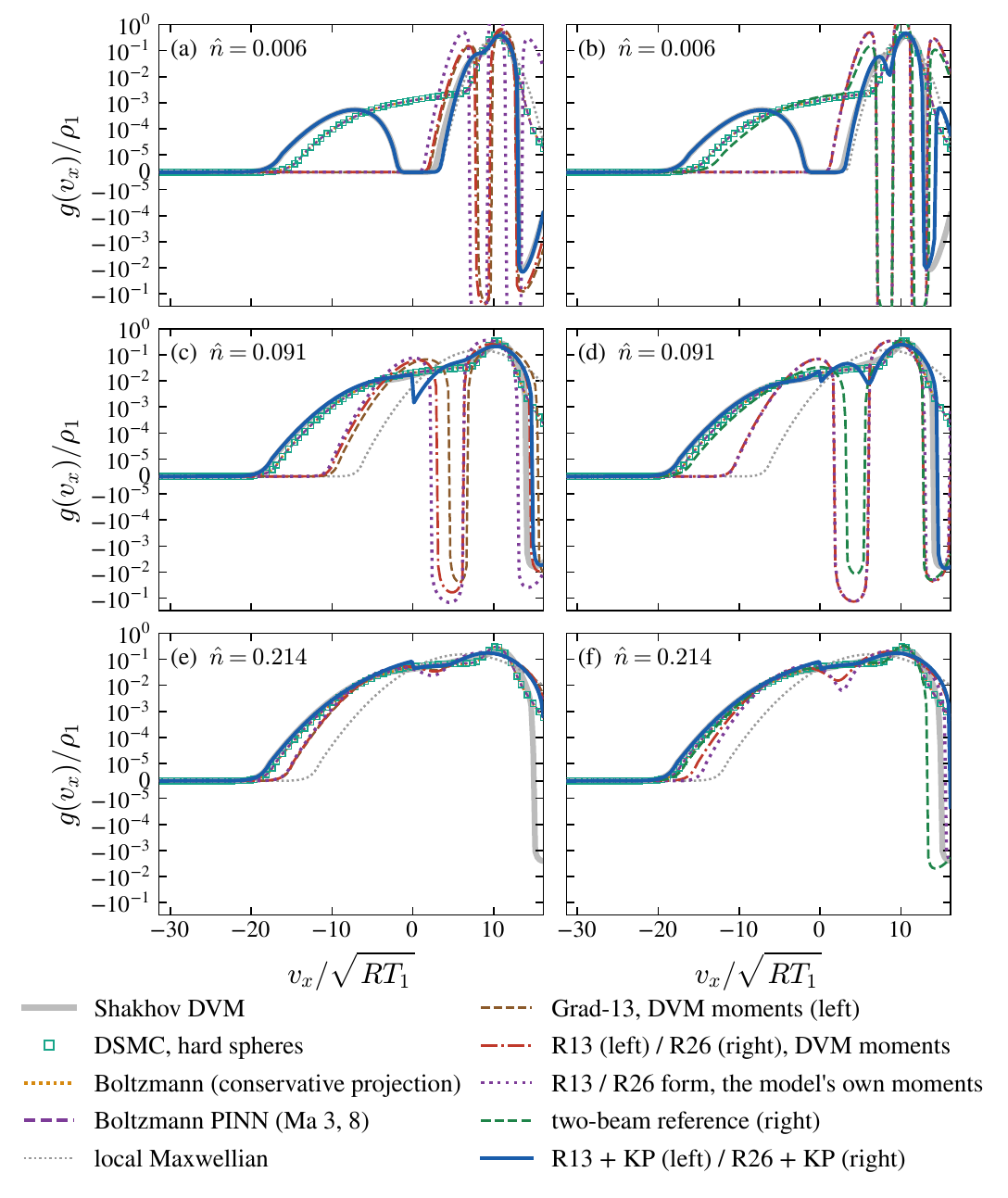}
\caption{Reduced distribution function at $\Ma=8$ at $\nh=0.006$, $0.091$ and $0.214$, reconstructed from moments. The vertical axis is linear between $\pm10^{-5}$ and logarithmic outside. Left: 13-moment forms; right: 26-moment forms. Kinetic references in every panel: Shakhov DVM (thick grey), DSMC (squares), projection and PINN solutions (dotted and dashed, hidden by the squares). Reconstructions: local Maxwellian; Grad 13-moment distribution with the DVM moments (left); R13 form (left) and Grad 26-moment form with the R26 closure (right), each with the DVM moments and with the moments of the corresponding model solution (``the model's own moments''); two-beam distribution of \S\,\ref{sec:twobeam} (right); kinetic-precursor distribution of R13 + KP (left) and of R26 + KP (right).}
\label{fig:fdist}
\end{figure}

The closure also provides a distribution function: the returning population of step (i), computed on a fine set of velocities, plus the Grad distribution of the remainder. Figure~\ref{fig:fdist} compares it at $\Ma=8$ with distributions reconstructed from moments in the manner of \citet{TimokhinBondar2025}, at the three positions of their study. The Grad 13-moment distribution and the R13 form, which adds the gradient values of $m$, $R$ and $\Delta$, have no molecules at $v<0$ at $\nh=0.006$ and oscillate with large negative lobes near the beam. The same holds for the 26-moment forms. This is the failure reported by \citet{TimokhinBondar2025}, and \S\,\ref{sec:carry} explains it: these forms are polynomials times the local Maxwellian, and the moments that they are asked to reproduce belong to molecules far outside its range. The kinetic-precursor distribution contains the returning group and follows the Shakhov DVM. It has a step at $v=v_c$, where the returning population joins the remainder; at $\nh=0.09$ the step is about a factor of ten.

\begin{table}
\begin{center}
\def~{\hphantom{0}}
\begin{tabular}{ccccccccc}
\toprule
$\Ma$ & $\nh$ & Maxwellian & Grad 13 & R13 form & R13 + KP & Grad 26 + R26 & two-beam & R26 + KP \\
\midrule
~3 & $10^{-3}$ & 0.0042 & 0.011 & 0.011 & 0.0007 & 0.050 & 0.021 & 0.0005 \\
~3 & $10^{-2}$ & 0.036~ & 0.082 & 0.087 & 0.0064 & 0.31~ & 0.11~ & 0.0036 \\
~3 & $0.1$ & 0.17~~ & 0.12~ & 0.13~ & 0.043~ & 0.24~ & 0.098 & 0.019~ \\[3pt]
~8 & $10^{-3}$ & 0.069~ & 0.27~ & 0.27~ & 0.0065 & 3.1~~ & 1.2~~ & 0.010~ \\
~8 & $10^{-2}$ & 0.25~~ & 0.58~ & 0.60~ & 0.038~ & 4.4~~ & 1.6~~ & 0.11~~ \\
~8 & $0.1$ & 0.31~~ & 0.19~ & 0.26~ & 0.13~~ & 0.48~ & 0.25~ & 0.14~~ \\[3pt]
20 & $10^{-3}$ & 0.50~~ & 1.5~~ & 1.5~~ & 0.037~ & 35~~~~ & 13~~~~ & 0.13~~ \\
20 & $10^{-2}$ & 0.49~~ & 0.68~ & 0.71~ & 0.17~~ & 6.6~~ & 2.4~~ & 0.33~~ \\
20 & $0.1$ & 0.29~~ & 0.22~ & 0.26~ & 0.19~~ & 0.40~ & 0.38~ & 0.20~~ \\
\bottomrule
\end{tabular}
\caption{Distance $E_f=[\int(g-g_{\mathrm{DVM}})^2\,\dd\hat v\,]^{1/2}$ between reconstructed reduced distributions and that of the Shakhov DVM, with $\hat v=v/\sqrt{2RT_1}$ and $g$ scaled so that its integral over $\hat v$ is $\rho/\rho_1$. The Grad 13 and R13 forms and the Grad 26 form with the R26 closure (``Grad 26 + R26'') use the DVM moments; the two-beam distribution and the kinetic-precursor distributions use the moments of the corresponding model solution.}
\label{tab:deltaf}
\end{center}
\end{table}

Table~\ref{tab:deltaf} gives the distance from the DVM distribution in the measure of \citet{TimokhinBondar2025}, restricted to the reduced distribution. For $\nh\le10^{-2}$ the R13 + KP distribution is $4$ to $42$ times closer to the DVM than the 13-moment forms and $3$ to $14$ times closer than the local Maxwellian; the 26-moment forms are further away than the 13-moment ones. At $\nh=0.1$, where the blending begins to hand over to the gradient closure, the advantage shrinks to a factor of $1.1$ to $3$.

Two limits of this distribution should be stated. It is not positive. Its negative part on the fast side of the beam is close to that of the Shakhov DVM, from which it inherits the target in (\ref{eq:integral}): at $\Ma=8$ and $\nh=0.006$ the integral of the negative part is $-0.018$ against $-0.015$ for the DVM, whereas the Grad 13, R13 and Grad 26 forms reach $-0.4$ to $-5$. The R26 + KP distribution has an additional small negative lobe from its 26-moment remainder. Secondly, it is the distribution of the Shakhov model. Compared with the hard-sphere distributions it is closer than the Grad 13, R13 and Grad 26 forms at all positions. Relative to the local Maxwellian it is closer at $\Ma=3$, and at $\Ma=8$ and $20$ only near $\nh=0.1$. Far ahead of the shock at $\Ma=8$ and $20$ it is further from the hard-sphere distribution than the local Maxwellian is ($0.51$ against $0.18$ at $\Ma=20$, $\nh=10^{-3}$), because the Shakhov returning molecules are faster and reach further than those of hard spheres (\S\,\ref{sec:twolaws}). For hard spheres the integration (\ref{eq:integral}) would have to be replaced by a kinetic calculation that follows the collision partners, for instance with a model of speed-dependent collision frequency such as that of \citet{YuanWu2022}. We have not built such a closure.

\section{R26: a two-beam closure and an interior singular point}
\label{sec:r26}

\subsection{Closure about a two-beam distribution}
\label{sec:twobeam}

R26 transports $m$, $R$ and $\Delta$, the moments in which R13 is least accurate inside the shock (figure~\ref{fig:higher}). The exact-closure test of \S\,\ref{sec:plain} showed, however, that R26 with its standard closure fails inside the shock even when the precursor is right. The standard closure evaluates (\ref{eq:closure}) with Grad's 26-moment distribution, a polynomial times one Maxwellian. Inside a strong shock the gas is closer to a mixture of the upstream and downstream gases, the bimodal distribution of \citet{MottSmith1951}. We therefore take as reference in (\ref{eq:closure})
\begin{equation}
G=\rho_a\Mx(u_1,T_1)+\rho_b\Mx(u_2,T_2)+\Mx(u,T)\,Q_{26},\qquad
\rho_b=\frac{u_1(\rho-\rho_1)}{u_1-u_2},\quad \rho_a=\rho-\rho_b ,
\label{eq:twobeam}
\end{equation}
where $\Mx(u,T)$ is a Maxwellian of unit density. We call $G$ the two-beam distribution. The two beams reproduce the local density and mass flux. The last term is a Grad-type polynomial correction about the local Maxwellian whose coefficients are chosen so that $G$ has the local values of $T$, $\sigma$, $q$, $m$, $R$ and $\Delta$ and leaves $\rho$ and $u$ unchanged (appendix~\ref{app:equations}). The only inputs besides the transported moments are the two end states.

Tested a priori on the DVM fields, the two-beam reference gives $\psi$ and $\Omega$ the right sign and shape ahead of the midpoint, where the standard closure fails (figure~\ref{fig:apriori}). Over $0.1\le\nh\le0.9$ at $\Ma=20$ the root-mean-square error falls from $19.6$ to $11.0\,\%$ of the range for $\psi$ and from $27.2$ to $14.7\,\%$ for $\Omega$; for $\phi$ it rises slightly, from $14.3$ to $15.6\,\%$. Further upstream the two-beam closure also falls below the kinetic values, as any gradient closure must (\S\,\ref{sec:apriori}), and the kinetic-precursor closure takes over there. For R26 it uses $N_r=8$ and replaces $\phi$, $\psi$ and $\Omega$ with full weight for $\nh\le0.025$, with weight $0.75$ for $0.06\le\nh\le0.1$ and with a weight that falls to zero at $\nh=0.3$ (appendix~\ref{app:numerics}).

We refer to this model as R26 + KP with the two-beam closure. It has solutions at Mach numbers of 3, 5, 8, 12 and 20 on grids of $2000$, $4000$ and $8000$ intervals; Newton's method converges in five to eight iterations from the DVM moments on the coarsest grid. The profiles on the two finest grids differ by $0.02$--$0.15\,\%$ of their range (table~\ref{tab:grid}).

\begin{figure}
\centering
\includegraphics[height=0.78\textheight]{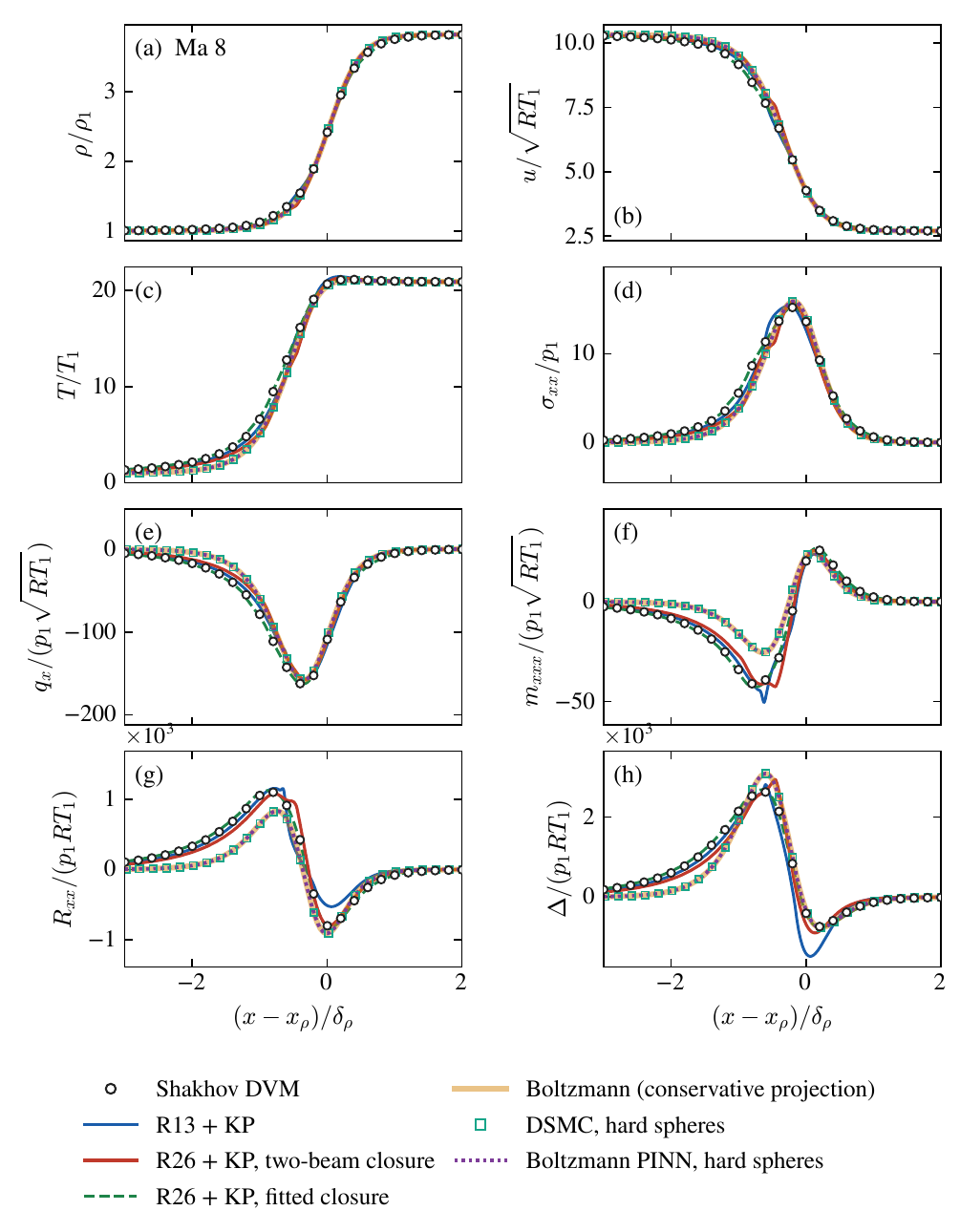}
\caption{All transported moments at $\Ma=8$ against distance scaled with the density thickness of each solution. Moment equations for the Shakhov model: R13 + KP (blue; its $m$, $R$ and $\Delta$ are the closed values), R26 + KP with the two-beam closure (red) and with the fitted closure (green dashed). Kinetic solutions: Shakhov DVM (circles) and, for hard spheres, the projection solution (thick light orange), DSMC (squares) and the PINN solution (dotted purple). The corresponding figures for $\Ma=3$ and $20$ are in appendix~\ref{app:figures}.}
\label{fig:allmoments}
\end{figure}

Over the central part of the shock this model is the most accurate one without fitted coefficients that we obtained. Its differences from the DVM (figure~\ref{fig:error}) are $0.7$--$1.2\,\%$ for the density, $1.0$--$1.5\,\%$ for the temperature, $2.2$--$2.9\,\%$ for the stress and $1.9$--$3.2\,\%$ for the heat flux. They are below those of R13 + KP in every quantity at every Mach number and about half as large for the stress. The gain comes from the transported $R$ and $\Delta$, which follow the DVM downstream of the midpoint where the R13 values do not (figure~\ref{fig:allmoments}\textit{g},\textit{h}). At the same physical positions in the precursor its density rise is within $6\,\%$ of that of the DVM down to $\nh=10^{-5}$.

The model has two shortcomings. The density thickness exceeds that of the DVM by $6\,\%$ at $\Ma=3$, $13\,\%$ at $\Ma=8$ and $14\,\%$ at $\Ma=20$, more than for R13 + KP at the two higher Mach numbers. The second is the subject of the rest of this section: the velocity, the stress and $R$ have a shoulder, and $\Delta$ an overshoot, about half a density thickness ahead of the midpoint (figure~\ref{fig:allmoments}).

The green curves in figures~\ref{fig:error} and \ref{fig:allmoments} belong to a comparison case. In it the terms of the standard R26 closure of $\phi$, $\psi$ and $\Omega$ are multiplied by quadratic polynomials of three local quantities, $\tau\sqrt{\theta}\,|\dd\rho/\dd x|/\rho$, $\sigma/p$ and $q/(p\sqrt{\theta})$, with $90$ coefficients fitted to the DVM values of these moments at Mach numbers of 2, 7, 10 and 15. With this fitted closure and the same kinetic precursor the profiles show no kink on the three grids from $\Ma=8$ to $20$, and their differences from the DVM over $0.1\le\nh\le0.9$ are $0.25\,\%$ for the density and $0.3$--$0.8\,\%$ for the other three quantities. We do not propose it as a model: it is fitted to the solution it is compared with, and over a wider interval that includes the foot of the shock its temperature and stress errors at $\Ma=20$ are no smaller than those of the two-beam closure. It shows that the R26 equations themselves admit accurate strong shocks without a visible kink when $\phi$, $\psi$ and $\Omega$ are accurate, so that what remains to be found is a closure.

\subsection{A kink in the profiles}
\label{sec:break}

\begin{figure}
\centering
\includegraphics[width=0.9\textwidth]{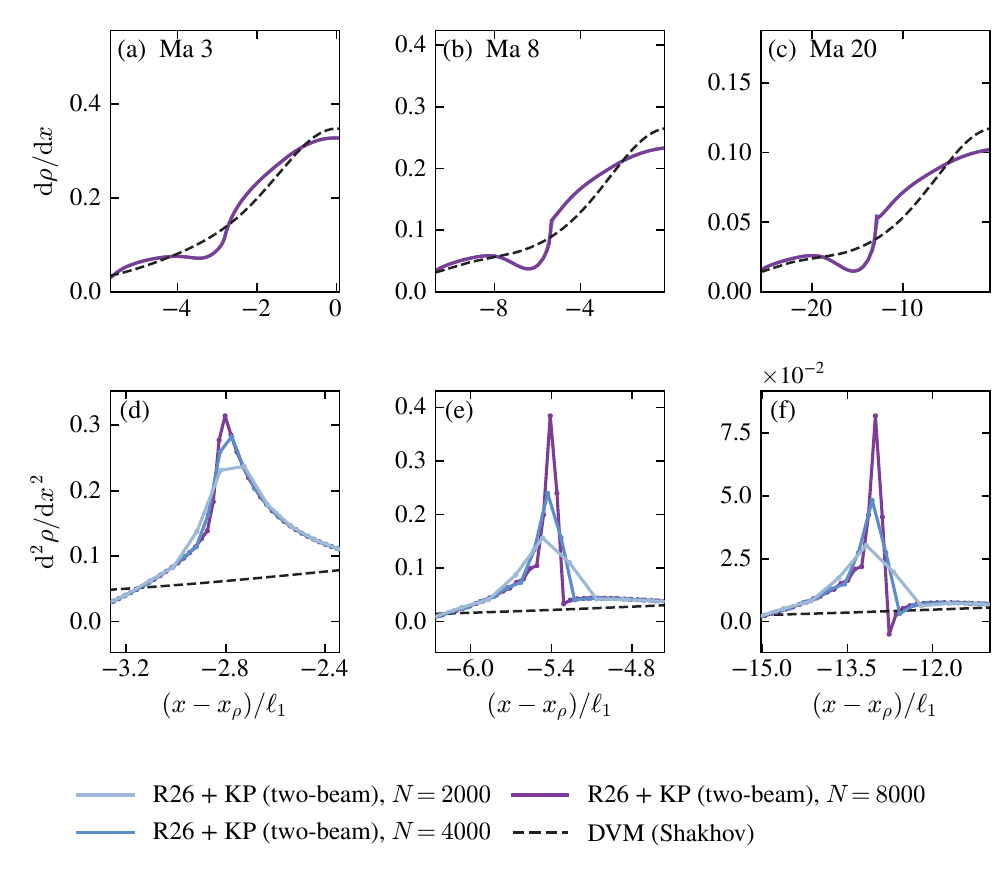}
\caption{Kink of R26 + KP with the two-beam closure at $\Ma=3$, $8$ and $20$. (\textit{a}--\textit{c}) Density gradient and (\textit{d}--\textit{f}) second derivative of the density on grids of $N=2000$, $4000$ and $8000$ intervals (dots mark grid points), and the Shakhov DVM (dashed). In (\textit{a}--\textit{c}) the three grids coincide.}
\label{fig:break}
\end{figure}

Figure~\ref{fig:break} shows the density gradient of the two-beam solution near the shoulder. The density is continuous and grid-converged, but its gradient changes abruptly at one point: at $\Ma=20$ on the finest grid it rises from $0.030$ to $0.054$ within six cells, where the gradient at the midpoint is $0.103$. We call this a kink. The second derivative there grows as the grid is refined. Per halving of the grid spacing its peak grows by factors of $1.1$--$1.2$ at $\Ma=3$ and of $1.4$--$1.7$ at Mach numbers of 5, 8 and 20. A smooth feature would give factors tending to one and a jump of the gradient a factor of two. The solutions at $\Ma\ge5$ are therefore not smooth, although the profiles themselves have converged; at $\Ma=3$ the kink is weak. The DVM solution is smooth at this place.

The kink does not move with the Mach number when it is located by the local state: it lies at $\nh=0.132$--$0.133$, where $u/\sqrt{\theta}$ is between $2.01$ and $2.05$, at Mach numbers of 3, 8 and 20. The local Mach number $u/\sqrt{5\theta/3}$ there is $1.56$--$1.59$, not one. It is not produced by the blending (\ref{eq:blend}). When the blending interval is shifted the kink stays at $\nh=0.13$, and the solution with the fitted closure, which uses the same blending, has none.

\subsection{The coefficient matrix of the gradients}
\label{sec:slopematrix}

To find where a steady solution can lose smoothness we write the equations as a first-order system. Let $\Uvec=(\rho,u,\theta,\sigma,q,m,R,\Delta)$. Five of the equations contain no closed moment: the three conservation laws and the two equations (\ref{eq:sigq}). Written for the fluxes of $1$, $v$, $v^2+r^2$, $v^2$ and $v(v^2+r^2)$ they have the form $\dd F_k(\Uvec)/\dd x=P_k(\Uvec)$, $k=1,\dots,5$, where the fluxes $F_k$ and the collision terms $P_k$ are functions of $\Uvec$ alone. The three closure relations (\ref{eq:closure}) for $A=\phi,\psi,\Omega$ are also first-order equations for $\Uvec$, because the reference $G$ is a function of $\Uvec$. Together,
\begin{equation}
\Nmat(\Uvec)\,\frac{\dd\Uvec}{\dd x}=\brhs,\qquad
\Nmat=\begin{pmatrix}\partial F_k/\partial\Uvec\\[2pt] \partial F_A/\partial\Uvec+S_A\,\boldsymbol{e}_u-\Theta_A\,\boldsymbol{e}_\theta\end{pmatrix},
\label{eq:slope}
\end{equation}
with $F_A=\avgG{v\Psi_A}$, $S_A=\avgG{v\,\partial\Psi_A/\partial c}$, $\Theta_A=\avgG{v\,\partial\Psi_A/\partial\theta}$ and unit vectors $\boldsymbol{e}_u$, $\boldsymbol{e}_\theta$ that select the gradients of $u$ and $\theta$. We call $\Nmat$ the gradient matrix. The first five components of $\brhs$ are $P_k$ and the last three are $-A/\tau$. With the blending (\ref{eq:blend}) the last three become $-(A-\chi\beta A_{KP})/[(1-\chi\beta)\tau]$, because $A_{KP}$ does not contain local gradients; the matrix $\Nmat$ is unchanged as long as $\chi\beta<1$. The remaining three equations, those for $m$, $R$ and $\Delta$, give the gradients of $\phi$, $\psi$ and $\Omega$ once $\dd\Uvec/\dd x$ is known. Equation (\ref{eq:slope}) therefore determines all gradients uniquely wherever $\det\Nmat\ne0$, and they can change abruptly only where
\begin{equation}
\det\Nmat(\Uvec)=0 .
\label{eq:detN}
\end{equation}
The matrix depends on the local state and on the closure, not on the solution elsewhere. Condition (\ref{eq:detN}) can thus be evaluated along any profile, kinetic or not, without solving the moment equations.

\begin{figure}
\centering
\includegraphics[width=0.92\textwidth]{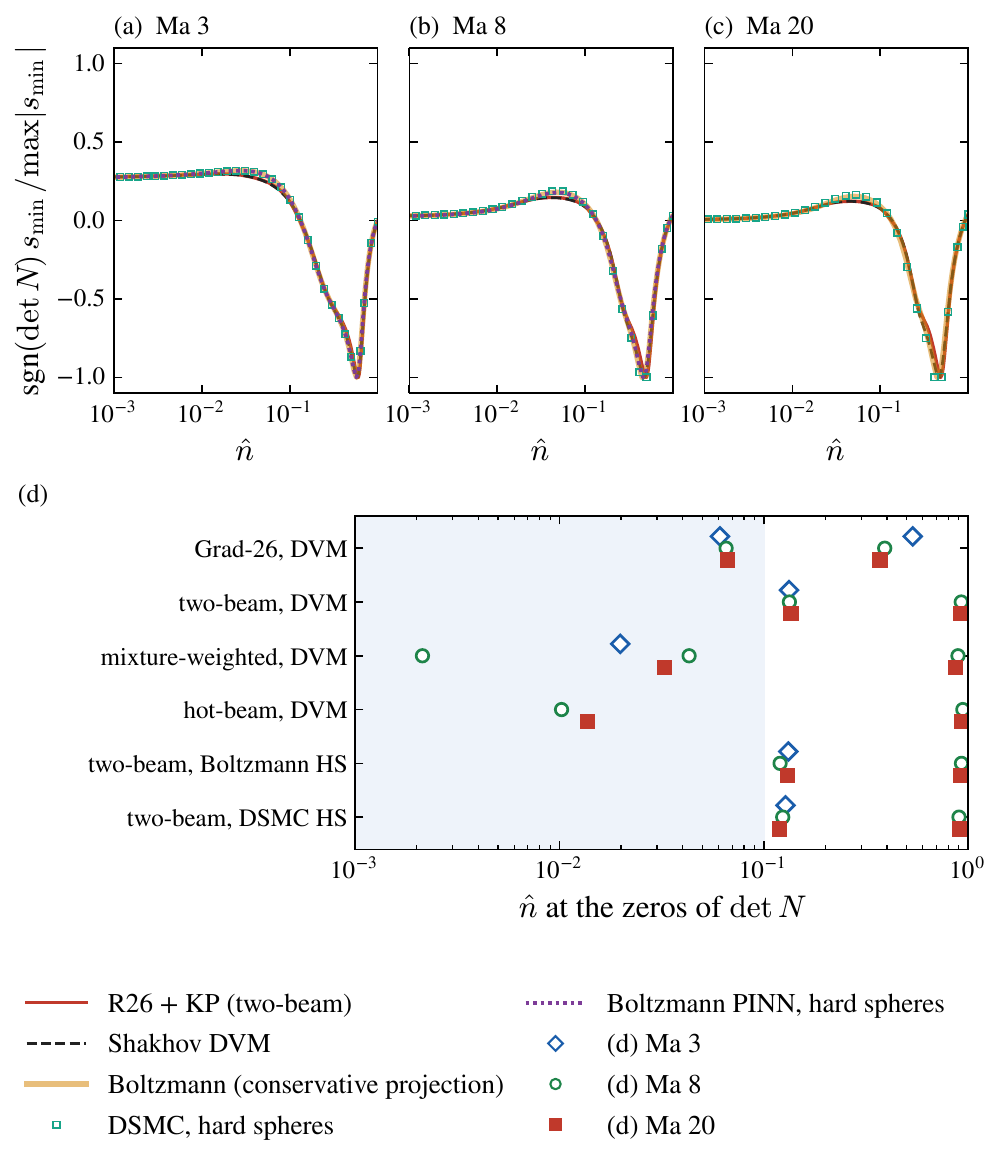}
\caption{Singular points of the steady R26 equations. (\textit{a}--\textit{c}) Smallest singular value $s_{\min}$ of the row-normalised gradient matrix $\Nmat$ of the two-beam closure, with the sign of $\det\Nmat$ and scaled with its largest magnitude, along the R26 + KP solution, the Shakhov DVM and the three hard-sphere (HS) solutions. (\textit{d}) Positions of the zeros of $\det\Nmat$ along the DVM profile for four reference distributions: Grad's 26-moment distribution (``Grad-26''); the two-beam distribution (\ref{eq:twobeam}); and two variants in which the polynomial correction multiplies the mixture of the two beams (``mixture-weighted'') or the hot beam (``hot-beam''). The last two rows give the zeros for the two-beam distribution along the hard-sphere profiles. Diamonds: $\Ma=3$; circles: $\Ma=8$; squares: $\Ma=20$. In the shaded range the kinetic-precursor closure has at least three quarters of its full weight.}
\label{fig:detN}
\end{figure}

Figure~\ref{fig:detN}(\textit{a}--\textit{c}) shows the smallest singular value $s_{\min}$ of $\Nmat$ for the two-beam closure, with the sign of the determinant, along five profiles. At $\Ma=8$ and $20$ the determinant is positive at both ends of the shock and negative in between. Its upstream zero lies at $\nh=0.12$--$0.14$ on every profile and at every Mach number, including the hard-sphere profiles, and along the moment solution it coincides with the kink: at $\Ma=8$ both lie at $x-x_\rho=-5.4\,\lone$, at $\Ma=20$ at $-13.0\,\lone$, and the determinant has no other zero ahead of the midpoint. The kink therefore lies at a singular point of the steady equations with this closure. It is a property of the model and not of the grid or of the solver. At the kink the kinetic-precursor closure still has $0.6$ of its full weight.

Other reference distributions move the singular point (figure~\ref{fig:detN}\textit{d}). For Grad's 26-moment distribution the upstream zero is at $\nh=0.065$, with a second one at $\nh=0.37$--$0.39$. If the polynomial correction in (\ref{eq:twobeam}) multiplies the two-beam mixture or the hot beam instead of the local Maxwellian, the upstream zero moves to $\nh=0.03$--$0.04$ or to $\nh=0.01$, inside the interval where the kinetic-precursor closure has most of its weight. These two variants are less accurate in the a priori test, and we could not compute their shock profiles: a continuation from the two-beam closure towards either of them stopped converging between one quarter and one half of the way. For all four reference distributions the determinant at $\Ma=8$ and $20$ is positive at both ends of the shock and negative in the core, with a downstream zero at $\nh=0.86$--$0.94$ for the two-beam variants. This is an observation; it does not follow from the end states. At $\Ma=3$ the two-beam closure has only the upstream zero, and the hot-beam variant has none.

\subsection{Frozen wave speeds}
\label{sec:frozen}

Which physical event does (\ref{eq:detN}) mark? The characteristic speeds of the hyperbolic part of the time-dependent equations are the first candidates, since a zero of such a speed is where hyperbolic moment systems form subshocks \citep{Weiss1995,BoillatRuggeri1998}. They do not explain the kink. At equilibrium the characteristic speeds of the 26-moment hyperbolic part are $0$, $0$, $\pm1.008$, $\pm1.449$ and $\pm2.757$ times $\sqrt{\theta}$ relative to the gas; inside the shock they depend on the non-equilibrium moments, and along the two-beam solution they vanish where $u/\sqrt{\theta}$ is $5.2$--$5.8$, $1.5$ and $1.1$, not at $2.05$. The solution with the fitted closure has zeros at the same places and no kink, and neither solution has a kink at them.

The relevant speeds are those of a reduced problem. Consider the time-dependent form of the five balance laws without closed moments, $\partial\Phi_k/\partial t+\partial F_k/\partial x=P_k$, where $\Phi_k(\Uvec)$ are the densities whose fluxes are $F_k$. A disturbance $\delta\Uvec$ that leaves the three closure relations unchanged lies in the null space of the three closure rows $\Nmat_A$ of (\ref{eq:slope}). For such a disturbance the closed moments do not respond, and only the five balance laws act. With the columns of $\mathsfbi{W}$ spanning the null space of $\Nmat_A$, the propagation speeds $\lambda$ of these disturbances are the eigenvalues of the generalised problem
\begin{equation}
\frac{\partial\boldsymbol{F}}{\partial\Uvec}\mathsfbi{W}\boldsymbol{a}=\lambda\,\frac{\partial\boldsymbol{\Phi}}{\partial\Uvec}\mathsfbi{W}\boldsymbol{a}.
\label{eq:pencil}
\end{equation}
We call them frozen wave speeds, by analogy with the frozen speed of sound of a relaxing gas, and refer to (\ref{eq:pencil}) as the reduced pencil. Since $\Nmat$ is singular exactly when $\partial\boldsymbol{F}/\partial\Uvec$ is singular on the null space of $\Nmat_A$, condition (\ref{eq:detN}) holds where a real frozen speed is zero: one frozen wave is then stationary in the frame of the shock, as the sound wave is at the sonic point of a nozzle.

\begin{figure}
\centering
\includegraphics[width=0.92\textwidth]{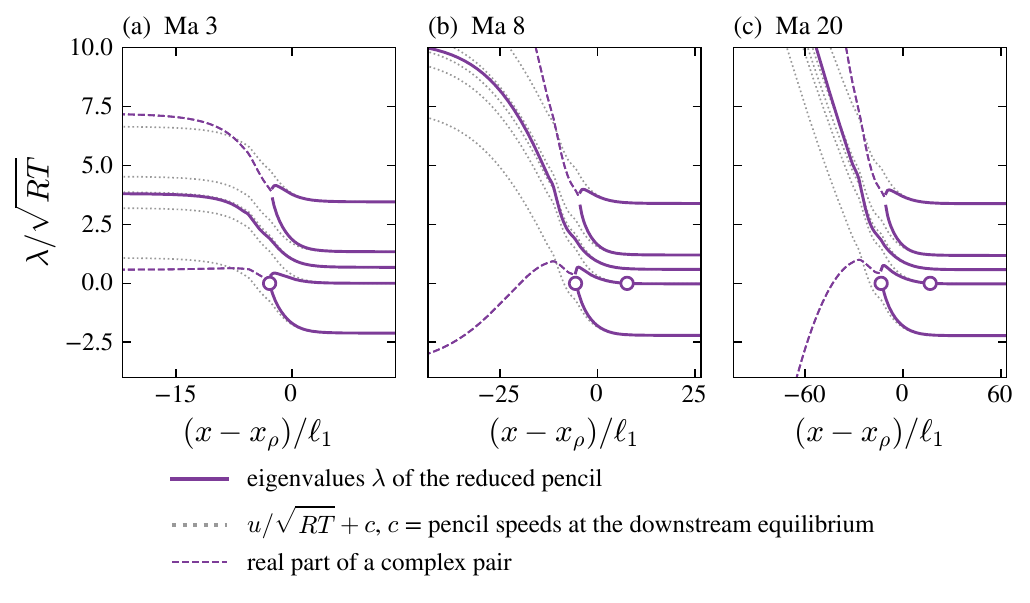}
\caption{Frozen wave speeds, the eigenvalues $\lambda$ of the reduced pencil (\ref{eq:pencil}), for R26 with the two-beam closure, in units of the local $\sqrt{\theta}$, along the R26 + KP solution on $8000$ intervals. Solid: real eigenvalues; dashed: real part of a complex pair. Dotted grey: $u/\sqrt{\theta}+c$ with $c$ the five speeds relative to the gas at the downstream equilibrium state. Circles mark the zeros of a real eigenvalue; they coincide with the zeros of $\det\Nmat$.}
\label{fig:frozen}
\end{figure}

Figure~\ref{fig:frozen} shows the five frozen speeds along the two-beam solution. At the downstream equilibrium state they are real: $u$, $u\pm0.61\sqrt{\theta}$ and $u\pm2.80\sqrt{\theta}$ at $\Ma=8$, with $0.67$ and $2.78$ at $\Ma=3$ and $0.60$ and $2.80$ at $\Ma=20$. These numbers differ from the characteristic speeds quoted above and from those of Grad's 13-moment equations ($0$, $\pm0.813$ and $\pm2.131$ times $\sqrt{\theta}$), because the closure relations depend on the reference distribution. Downstream the gas moves with $u_2/\sqrt{\theta_2}=0.59$ at $\Ma=8$ and $0.58$ at $\Ma=20$, which is below $0.61$ and $0.60$, so two frozen speeds are negative there. At $\Ma=3$, $u_2/\sqrt{\theta_2}=0.674$ lies just above $0.671$ and only one is negative. Far upstream four of the five speeds form two complex pairs at all three Mach numbers, so the reduced problem is not hyperbolic in the precursor; a complex pair does not change the sign of $\det\Nmat$. Inside the shock the pairs become real. At $\Ma=8$ and $20$ one member of a pair, which emerges one to two $\lone$ ahead of the kink, passes through zero there and becomes the speed $u-2.80\sqrt{\theta}$ downstream; the speed $u-0.61\sqrt{\theta}$ passes through zero behind the midpoint. These are the two zeros of $\det\Nmat$. At $\Ma=3$ only the first crossing occurs. The number of zeros in figure~\ref{fig:detN} thus equals the number of negative frozen speeds downstream. We computed the frozen speeds for the two-beam and the Grad 26-moment references only.

\subsection{Compatibility at the singular point}
\label{sec:compat}

A solution can pass a singular point $x_*$ of (\ref{eq:slope}) with bounded gradients only if the right-hand side has no component along the left null vector $\lnull$ of $\Nmat$ at that point,
\begin{equation}
\lnull^{\mathsf T}\brhs=0 ,
\label{eq:compat}
\end{equation}
as at the sonic point of a nozzle. If $\dd\Uvec/\dd x$ has finite limits on both sides of $x_*$, both limits satisfy $\Nmat(x_*)\,\dd\Uvec/\dd x=\brhs(x_*)$, and multiplication by $\lnull^{\mathsf T}$ gives (\ref{eq:compat}). The two limits may still differ by a multiple of the right null vector $\rnull$, because $\Nmat(x_*)\rnull=0$: the solution can arrive at $x_*$ on one branch of solutions and leave it on another, with a corner in its profiles. If (\ref{eq:compat}) fails, the gradient along $\rnull$ is unbounded near $x_*$.

\begin{figure}
\centering
\includegraphics[width=0.84\textwidth]{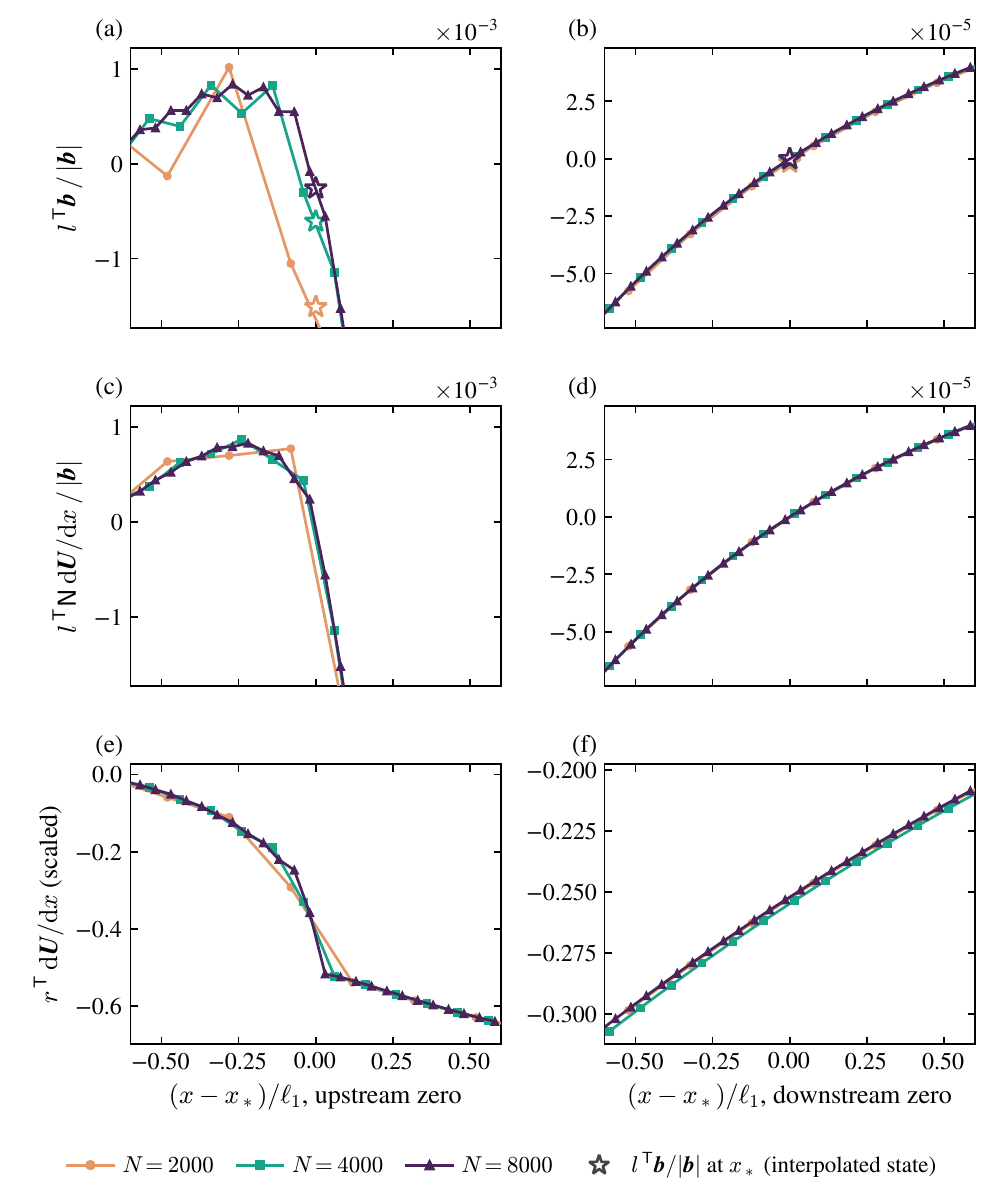}
\caption{Compatibility at the two zeros $x_*$ of $\det\Nmat$ along R26 + KP with the two-beam closure at $\Ma=8$, on grids of $N=2000$, $4000$ and $8000$ intervals. (\textit{a},\textit{b}) $\lnull^{\mathsf T}\brhs/|\brhs|$ (written $l^{\mathsf T}b$ in the axis labels) with $\brhs$ from the right-hand side of (\ref{eq:slope}), near the upstream (\textit{a}) and the downstream (\textit{b}) zero; stars: value at $x_*$ for the state interpolated to $x_*$. (\textit{c},\textit{d}) The same quantity evaluated as $\lnull^{\mathsf T}\Nmat\,\dd\Uvec/\dd x$ with the gradients of the solution. (\textit{e},\textit{f}) Gradient along the right null vector, $\rnull^{\mathsf T}\dd\Uvec/\dd x$, in the scaled variables.}
\label{fig:compat}
\end{figure}

To test this on the computed solutions we evaluate $\brhs$ from the right-hand side of (\ref{eq:slope}): the collision terms $P_k$ at the local state and $-(A-\chi\beta A_{KP})/[(1-\chi\beta)\tau]$ with the values of $\phi$, $\psi$, $\Omega$, $A_{KP}$ and $\chi\beta$ of the solution. The first five components are local functions of the state; the last three use the closed moments as the solver forms them, with differences between neighbouring nodes (appendix~\ref{app:numerics}), and not the central differences of the transported moments used in figure~\ref{fig:compat}(\textit{c},\textit{d}). Where the solution is smooth, $\Nmat\,\dd\Uvec/\dd x$ agrees with this $\brhs$ to $1.5\times10^{-4}|\brhs|$ on the finest grid, and the difference falls by a factor of about four per halving of the grid spacing. The rows of $\Nmat$ are normalised, the variables are scaled by their local magnitudes, and $\lnull$ and $\rnull$ are the left and right singular vectors of the smallest singular value.

Figure~\ref{fig:compat} shows the result at $\Ma=8$. At the downstream zero $\lnull^{\mathsf T}\brhs$ passes through zero at $x_*$, to $10^{-7}|\brhs|$ on the finest grid, and the gradients change smoothly. At the upstream zero $\lnull^{\mathsf T}\brhs$ is nearly constant, about $8\times10^{-4}|\brhs|$, between $0.4$ and $0.15\,\lone$ upstream of $x_*$; closer to $x_*$ it decreases and changes sign. Its value at $x_*$ is $1.5\times10^{-3}$, $6.1\times10^{-4}$ and $2.6\times10^{-4}$ times $|\brhs|$ on the three grids, and its zero lies $0.18$, $0.067$ and $0.026\,\lone$ upstream of $x_*$. At $\Ma=20$ it decreases in the same ratio, and at $\Ma=3$ by a factor of four per halving (appendix~\ref{app:figures}). Condition (\ref{eq:compat}) is therefore met at both zeros. The gradients stay bounded: the largest gradient along $\rnull$ within $0.5\,\lone$ of the upstream zero changes by at most $2\,\%$ between the two finest grids.

The kink is thus a corner at a compatible singular point. The solution reaches $x_*$ on one branch and leaves it on another, and the change of its gradient across $x_*$ is aligned with $\rnull$, with a cosine of $0.998$ to $1.000$ (figure~\ref{fig:compat}\textit{e}); on the finest grid the one-sided limits of the density gradient, from second-order one-sided differences, are $0.083$ and $0.115$ at $\Ma=8$ and $0.037$ and $0.053$ at $\Ma=20$. At $\Ma=3$ no jump is detectable at this resolution. The final approach to (\ref{eq:compat}) from upstream extends over about $0.15\,\lone$ at $\Ma=3$, six cells of the finest grid, but over only two to three cells at $\Ma=8$ and one cell at $\Ma=20$. The grids therefore do not resolve the local form of the solution there, which agrees with the growth of the second derivative by $1.4$--$1.7$ per halving (\S\,\ref{sec:break}). The same quantity evaluated as $\lnull^{\mathsf T}\Nmat\,\dd\Uvec/\dd x$, with the gradients of the solution (figure~\ref{fig:compat}\textit{c},\textit{d}), shows the same plateau; it uses the gradients of the solution directly and does not resolve the final decrease. This analysis does not explain why the solution changes branch at $x_*$; the fitted closure of \S\,\ref{sec:twobeam} shows that the R26 equations also admit strong-shock solutions without a visible kink.

\subsection{Consequences for closures of R26}
\label{sec:consequences}

Three modifications that might be expected to remove the kink do not. A relaxation of the closed moments towards the gradient closure along the mean flow keeps the zero at $\nh=0.12$ and adds further ones, and it is less accurate, because the kinetic values of $\phi$, $\psi$ and $\Omega$ extend further upstream than the gradient values, not further downstream: the information travels with the returning molecules. Adding the next terms of the expansion that leads to (\ref{eq:closure}) moves the zero downstream, to $\nh=0.14$--$0.21$. Shifting the blending to $0.3\le\nh\le0.6$, so that the kinetic-precursor closure has three quarters of its weight at the singular point, reduces the growth of the second derivative to $1.1$--$1.2$ per grid halving but produces an overshoot where the blending ends.

Two observations indicate what a remedy has to do. First, the kink depends on the closure of $\psi$ and $\Omega$. Replacing only $\psi$ in the two-beam closure by its fitted counterpart removes the kink at $\nh=0.13$ at both Mach numbers tested, 8 and 20 (at $\Ma=20$ a weaker feature remains far upstream, at $\nh=0.03$); replacing only $\Omega$ also removes it there but produces a new jump of the gradient at $\nh\approx0.10$. We did not evaluate the gradient matrix of the fitted closure, so we cannot say whether its singular point has moved or is passed smoothly. Secondly, the singular point is absent in a formulation that treats molecules with $v>0$ and $v<0$ separately. In the half-moment model of \citet{DubrocaKlar2002} each half space has its own moments and its own exponential closure, the gradient matrix is block diagonal, and the eigenvalues of each block have one sign, so that its determinant cannot vanish. We evaluated a ten-moment version of such a closure a priori on the DVM fields. It reproduces $\phi$, $\psi$ and $\Omega$ in the precursor closely, but in the rear half of the shock its errors in $\phi$ and $\psi$ are about twice those of the two-beam closure. A closure that is one-sided ahead of the singular point and of gradient type behind it would combine the two properties; we have not obtained such solutions on fine grids.

The kinks that \citet{Timokhin2017} found in several variants of R13 at Mach numbers of 4 and above lie at the point of local Mach number one (their figure 11) and have not been explained. For the original variant our steady solutions are smooth there (appendix~\ref{app:numerics}), and the R26 kink of this section lies at a local Mach number of $1.56$--$1.59$; the two are different features. The R13 equations have the structure of (\ref{eq:slope}): the three conservation laws and the closure relations for $m$ and for the combination $R/2+\Delta/6$ that enters (\ref{eq:q}) form a gradient matrix of five rows for $(\rho,u,\theta,\sigma,q)$. The analysis of this section applies to them; we have not carried it out for their variants.

\section{Conclusions}
\label{sec:conclusions}

In the precursor of a strong shock the gas consists of two populations, and the smaller one carries the non-equilibrium moments: where the density has completed a thousandth of its rise, one molecule in one or two thousand carries most of the stress and heat flux and nearly all of the higher moments. This fact, established here for two relaxation models and by three different solutions for hard spheres, accounts for several separate observations about moment equations in shock waves.

It explains why gradient closures fail in the precursor, for R13 and for R26 alike. A regularised closure builds the highest moments from local gradients of a polynomial correction to the local Maxwellian. In the precursor those moments are carried by molecules that lie outside the range of that Maxwellian and whose number is set inside the shock. Transporting more moments does not change this, which is consistent with the finding of \citet{CaiTorrilhon2019} that the front does not improve with the number of moments, and it is the reason why distribution functions reconstructed from moments fail there \citep{TimokhinBondar2025}.

The number of returning molecules is linked to the density rise by the conservation of mass, momentum and energy; to leading order the two are proportional, and the stress and heat flux of the forward gas account for the rest of the density rise. The factor depends on the speeds of the returning molecules and so on the collision model: relaxation models with a speed-independent collision frequency select fast molecules, hard spheres do not. For this reason the precursor of a relaxation model is longer than that of the hard-sphere gas in physical distance and grows with the Mach number, and far ahead of the shock, at equal density rise, it contains about half as many returning molecules, which are more than twice as fast. The relation between temperature rise and density rise, in contrast, is almost the same for both.

For R13 the returning molecules were the main missing element at high Mach numbers. When they are supplied by integrating the kinetic equation along sixteen negative velocities, and one term of the gradient closure is omitted, the equations have grid-converged solutions up to a Mach number of 20 with the correct precursor (temperature rise and heat flux within $0.4$--$3.4\,\%$ of the kinetic values at $1\,\%$ and $0.1\,\%$ of the density rise), and the distribution function of the closure contains the returning group. The accuracy over the central part of the shock stays that of R13. What limited R13 in strong shocks was thus not the number of moments.

For R26 the obstacle is of a different kind. The steady equations have an interior singular point where a frozen wave, a wave for which the closed moments do not respond, is stationary in the frame of the shock. A solution passes this point with bounded gradients only if it meets a compatibility condition. The computed solution with the two-beam closure meets it, but it arrives on one branch of solutions and leaves on another, so that its gradient jumps there: the result is a weak kink. The determinant of the gradient matrix can be evaluated along any kinetic profile, which gives a test of a candidate closure before any moment equation is solved. The kinks reported for variants of R13 \citep{Timokhin2017} lie at a local Mach number of one, where our steady solutions of their original variant are smooth (appendix~\ref{app:numerics}); the R26 kink lies at a local Mach number of about $1.6$.

The study has clear limits. The moment equations and the closure are those of the Shakhov model with the viscosity law of Maxwell molecules, and one flow was considered. For hard spheres the integration along characteristics must be replaced by a kinetic calculation that follows the collision partners, since these renew the returning group. For R26 a closure is needed that is one-sided ahead of the singular point, where the half-moment formulation has no singular point, and accurate behind it. A further step is the bow shock of a hypersonic rarefied flow, where returning molecules can be expected to play the same part.

\clearpage
\section*{Funding}
This research received no specific grant from any funding agency, commercial or not-for-profit sectors.

\section*{Declaration of interests}
The author reports no conflict of interest.

\section*{Data availability statement}
The kinetic reference solutions, the moment-equation solver with the kinetic-precursor closure, and the scripts that produce the figures are available from the author on reasonable request.

\section*{Declaration of artificial-intelligence-assisted technologies}
The author used Claude (Anthropic) to develop and test the computer codes of this study and for language editing. The author reviewed the codes, the results and the text and takes full responsibility for the manuscript.

\appendix
\section{Equations for the third- and fourth-order moments}
\label{app:equations}

For $A=m$, $R$ and $\Delta$ the weights in (\ref{eq:transport}) are
\begin{equation}
\Psi_m=c^3-\tfrac35\,cC^2,\qquad
\Psi_R=(C^2-7\theta)\left(c^2-\tfrac13C^2\right),\qquad
\Psi_\Delta=C^4-15\,\theta^2 ,
\end{equation}
where the last one is to be read as $\Delta=\avg{C^4}-15\rho\theta^2$. With $v=u+c$ the first average in (\ref{eq:transport}) is $\avg{v\Psi_A}=uA+\avg{c\,\Psi_A}$, and the fluxes $\avg{c\,\Psi_A}$ are exact linear combinations of the moments (\ref{eq:moments}):
\begin{subequations}
\label{eq:fluxes}
\begin{align}
\avg{c\,\Psi_m}&=\phi+\tfrac{9}{35}\left(R+7\theta\sigma\right),\\
\avg{c\,\Psi_R}&=\psi+\tfrac{4}{15}\,\Omega+2\theta m+\tfrac{56}{15}\,\theta q,\\
\avg{c\,\Psi_\Delta}&=\Omega+28\,\theta q .
\end{align}
\end{subequations}
These relations show where $\phi$, $\psi$ and $\Omega$ enter. The other two averages in (\ref{eq:transport}) contain the transported moments and, for $R$, also $\phi$. For $\Delta$, for example, $\partial\Psi_\Delta/\partial c=4cC^2$ and $\partial\Psi_\Delta/\partial\theta=-30\,\theta$, so that
\begin{equation}
\frac{\dd}{\dd x}\left(u\Delta+\Omega+28\theta q\right)+\left(8uq+4R+\tfrac43\Delta+28\theta\sigma+20\rho\theta^2\right)\frac{\dd u}{\dd x}+30\rho u\theta\frac{\dd\theta}{\dd x}=-\frac{\Delta}{\tau}.
\end{equation}
The products $u\,\dd u/\dd x$ and $u\,\dd\theta/\dd x$ can be eliminated with the momentum and energy equations to recover the usual form of the equation. In the computations we keep the form (\ref{eq:transport}). The averages over the reference distribution in (\ref{eq:closure}) are evaluated by Gaussian quadrature in $c$ and $r^2$.

Grad's distributions are polynomials times the local Maxwellian. With $\xi=c/\sqrt{\theta}$ and $\zeta^2=C^2/\theta$, the 26-moment distribution for an axially symmetric flow is
\begin{equation}
f_{26}=\rho\,\Mx(u,T)\sum_{i=1}^{8}\alpha_iB_i,\qquad
\boldsymbol{B}=\left(1,\ \xi,\ \zeta^2-3,\ \xi^2-\tfrac13\zeta^2,\ \xi(\zeta^2-5),\ \xi^3-\tfrac35\xi\zeta^2,\ \zeta^2\left(\xi^2-\tfrac13\zeta^2\right),\ \zeta^4\right),
\label{eq:grad26}
\end{equation}
where $\Mx(u,T)$ is the Maxwellian of unit density, and the coefficients $\alpha_i$ follow from a linear system which states that $f_{26}$ has the given values of $\rho$, $u$, $T$, $\sigma$, $q$, $m$, $R$ and $\Delta$. The 13-moment distribution keeps the first five polynomials. The correction $\Mx(u,T)\,Q_{26}$ in the two-beam reference (\ref{eq:twobeam}) is of the form (\ref{eq:grad26}); its coefficients are determined by the differences between the transported moments and the moments of the two beams, so that it carries no density and no momentum.

\section{Numerical method and tests}
\label{app:numerics}

\subsection{Discretisation and solution}

The unknowns are $u$ and $\sigma$ (R13), or $u$, $\sigma$, $m$, $R$ and $\Delta$ (R26), at the nodes of a uniform grid of $N$ intervals of width $h$; $\rho$, $T$ and $q$ follow from (\ref{eq:conservation}). The upstream and downstream states are imposed at the two ends. The closed moments are evaluated at the cell centres, and the balance equations are written at the nodes with second-order central differences. The domain is that of the DVM solution of the same Mach number, for example $-290\,\lone\le x\le110\,\lone$ at $\Ma=8$.

For the returning population the reduced distributions $g_j$, $k_j$ and $l_j$ at the $N_r$ velocities are additional unknowns at the nodes. Equation (\ref{eq:integral}) is advanced from node $i+1$ to node $i$ by
\begin{equation}
g_{j,i}=g_{j,i+1}E+g^{*}_{j,i+1}(1-E)+\left(g^{*}_{j,i}-g^{*}_{j,i+1}\right)\left(1-\frac{1-E}{a}\right),\qquad
E=\mathrm{e}^{-a},\quad a=\frac{\delta s_i}{|v_j|},
\label{eq:sweep}
\end{equation}
with $\delta s_i=\tfrac12h\,(1/\tau_i+1/\tau_{i+1})$, and likewise for $k$ and $l$. This update is exact when the target varies linearly with the optical depth inside the cell. The reduced targets of the Shakhov model are
\begin{equation}
g^{*}=g_M\left[1+a_q(c^2-3\theta)\right],\quad
k^{*}=2\theta g_M\left[1+a_q(c^2-\theta)\right],\quad
l^{*}=8\theta^2 g_M\left[1+a_q(c^2+\theta)\right],
\end{equation}
where $g_M=\rho(2\pi\theta)^{-1/2}\exp(-c^2/2\theta)$ and $a_q=(1-\Pra)\,q\,c/(5\rho\theta^3)$.

The blending weights in (\ref{eq:blend}) use the smooth step $H(t)=t^2(3-2t)$ for $0\le t\le1$, with $H=0$ for $t<0$ and $H=1$ for $t>1$. For R13 + KP,
\begin{equation}
\chi=\tfrac12\left[1-\tanh\left(\frac{\ln\nh-\ln0.1732}{0.5}\right)\right],
\end{equation}
which is centred at the geometric mean of $0.1$ and $0.3$. For R26 + KP,
\begin{equation}
\chi=\kappa(\nh)\,H\!\left(\frac{\ln0.3-\ln\nh}{\ln0.3-\ln0.1}\right),\qquad
\kappa=0.75+0.25\,H\!\left(\frac{\ln0.06-\ln\nh}{\ln0.06-\ln0.025}\right).
\end{equation}
The factor $\kappa$ keeps a quarter of the gradient closure for $\nh>0.06$. It was introduced after tests with the fitted closure of \S\,\ref{sec:twobeam} at $\Ma=5$, in which full weight of the kinetic-precursor closure there made the linearised equations for $R$ and $\Delta$ nearly singular (smallest singular value of the Jacobian $6\times10^{-12}$), and its limits were set so that the precursor of the DVM solution was retained. It was kept unchanged for the two-beam closure. In both models
\begin{equation}
\beta=H\!\left(\frac{\theta_r/\theta-0.1}{0.2}\right)H\!\left(\frac{\rho_r/\rho-0.5}{0.2}\right),
\end{equation}
where $\rho_r$ and $\theta_r$ are the density and temperature of the remainder. It equals one wherever $\chi>10^{-3}$ in the converged solutions.

The moment equations and (\ref{eq:sweep}) are solved together by Newton's method. The Jacobian is exact; it is obtained by forward-mode automatic differentiation, with one differentiation per colour of a three-colouring of the nodes. The iteration stops when the largest residual is below $10^{-9}$ of the residual of a hyperbolic-tangent profile with vanishing non-equilibrium moments. Finer grids are started from the solution on the next coarser grid. On the coarsest grid the starting guess is a solution of R13, an earlier solution of the coupled equations, or the moments of the DVM solution. Apart from the choices listed in \S\,\ref{sec:construction}, the DVM solution enters the models only in this way. A solution of R13 + KP on $32\,000$ intervals takes five to ten minutes on one processor core.

\subsection{Tests}

At $\Ma=2$ the R13 solver has an observed order of convergence of $2.0$ to $2.1$, and the gradient closures computed by the solver on the DVM fields agree with the direct evaluation of (\ref{eq:r13}) to $10^{-4}$. The R26 solver was compared with a finite-element solver of the same equations that was written independently for a separate study. The root-mean-square differences in $\rho$, $T$, $\sigma$ and $q$ are below $0.011\,\%$ of the range of each quantity at $\Ma=2$ and below $0.0011\,\%$ at $\Ma=3$, and the density thicknesses at $\Ma=3$ are $3.833$ and $3.832\,\lone$. The two-beam reference (\ref{eq:twobeam}) reproduces the transported moments to $5\times10^{-15}$.

\begin{figure}
\centering
\includegraphics[width=0.95\textwidth]{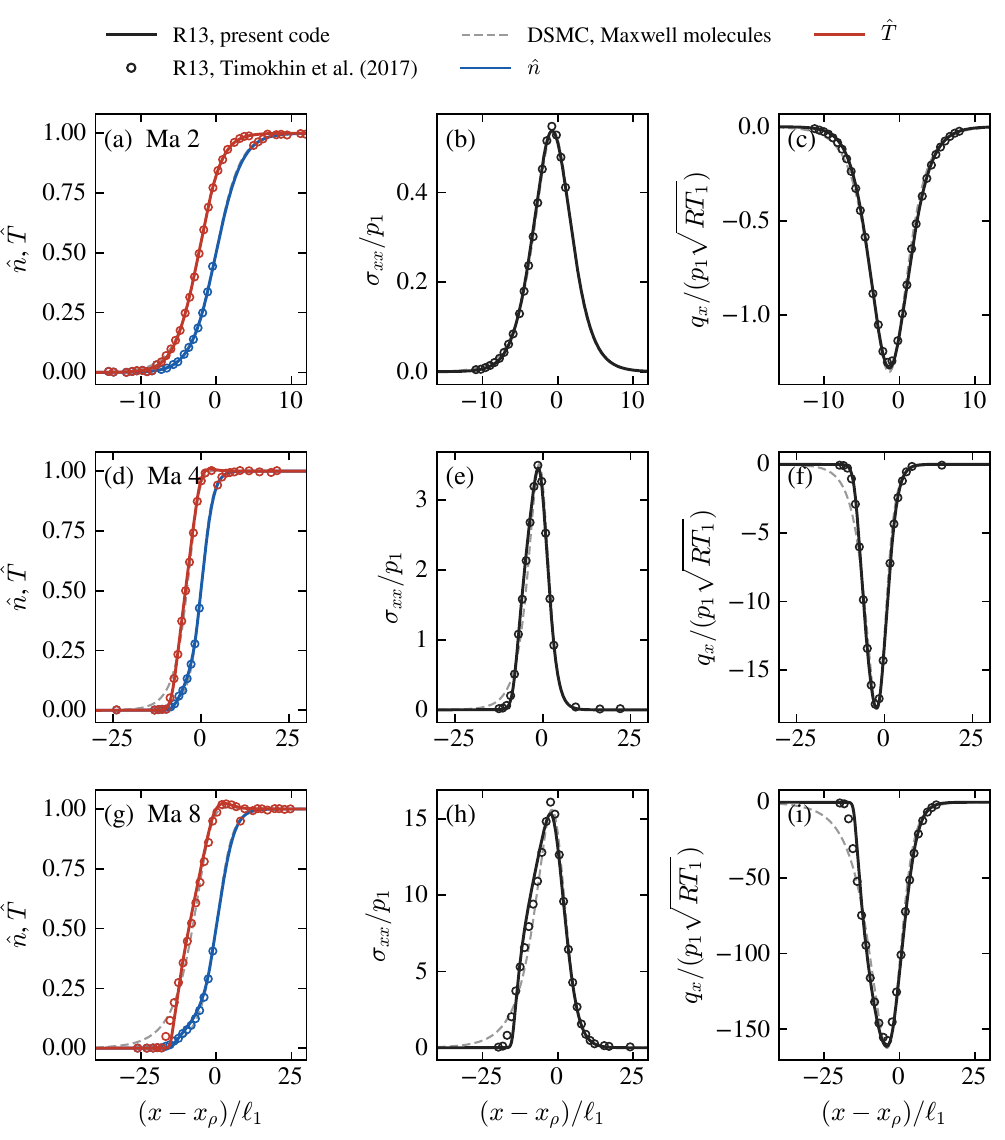}
\caption{R13 for Maxwell molecules \citep{StruchtrupTorrilhon2003}: steady solutions of the present solver on $8000$ intervals (lines) and the solutions of \citet{Timokhin2017} (``R13 2003 full'', circles, digitised from their figures 1--6) at $\Ma=2$ (\textit{a}--\textit{c}), $4$ (\textit{d}--\textit{f}) and $8$ (\textit{g}--\textit{i}). (\textit{a},\textit{d},\textit{g}) Normalised density $\nh$ and temperature $\hat T=(T-T_1)/(T_2-T_1)$; (\textit{b},\textit{e},\textit{h}) stress; (\textit{c},\textit{f},\textit{i}) heat flux. Grey dashed: our DSMC for Maxwell molecules. Their abscissa $x/\lambda$ is converted with $\lambda=(2/\upi)^{1/2}\lone$. Where another curve covers theirs in the original figures, the digitised points have gaps.}
\label{fig:timokhin}
\end{figure}

The R13 part of the solver was also compared with published shock profiles. With the collision terms of Maxwell molecules in place of those of the relaxation model, the equations are the R13 equations of \citet{StruchtrupTorrilhon2003}, the variant called ``2003 full'' by \citet{Timokhin2017}. They solved it with a high-order Godunov scheme and show its profiles at Mach numbers of 2, 4 and 8. Figure~\ref{fig:timokhin} compares their profiles, digitised from their figures, with our steady solutions on $8000$ intervals. Their length unit is the mean free path $\lambda=(2/\upi)^{1/2}\lone$ of \citet{Bird1994} for Maxwell molecules, and their stress and heat flux are scaled with $p_1$ and $p_1\sqrt{RT_1}$. We fixed these units by comparing their DSMC profiles with our own DSMC of the same molecular model (variable hard spheres with $\omega=1$, the code of the hard-sphere DSMC with the collision model changed), before comparing the R13 solutions. With these units the two DSMC profiles of density and temperature agree to $1.4\,\%$ of the jump. At $\Ma=2$ and $4$ the two R13 solutions agree to the accuracy of the digitising, with root-mean-square differences of $0.8$--$1.6\,\%$ of the range of $\rho$, $T$, $\sigma$ and $q$. At $\Ma=8$ the maxima of $\sigma$ and $q$ agree to $5$ and $2\,\%$ and lie at the same positions, but the upstream front of our solution is steeper: its temperature and heat flux begin to rise about $2\,\lone$ further downstream. Our profile changes by $0.01\,\%$ of its range between the two finest grids, so the difference is not a matter of our resolution; it may come from the numerical dissipation of their scheme, which we cannot test. \citet{Timokhin2017} also found kinks in this variant at the point of local Mach number one. In our steady solutions at $\Ma=4$ and $8$ the density has its largest curvature near that point, but the curvature converges with the grid ($0.104$, $0.105$ and $0.105$ at $\Ma=4$ on $2000$, $4000$ and $8000$ intervals), and the change of the density gradient across two cells halves with the cell width. The steady solution therefore has no kink there.

Table~\ref{tab:grid} lists the difference between the two finest grids for both models. The measure is the largest difference in $\rho$, $u$, $T$, $\sigma$ and $q$ at common nodes, divided by the range of the quantity, after both profiles have been centred at the density midpoint.

\begin{table}
\begin{center}
\def~{\hphantom{0}}
\begin{tabular}{cccc}
\toprule
 & \multicolumn{2}{c}{R13 + KP, $N=16\,000$ and $32\,000$} & R26 + KP (two-beam), $N=4000$ and $8000$ \\
$\Ma$ & profiles (\%) & largest density gradient (\%) & profiles (\%) \\
\midrule
~3 & 0.002 & 0.0003 & 0.020 \\
~5 & 0.004 & 0.3~~~ & 0.071 \\
~8 & 0.005 & 1.1~~~ & 0.114 \\
10 & 0.006 & 1.4~~~ & -- \\
12 & 0.006 & 1.5~~~ & 0.137 \\
15 & 0.006 & 1.7~~~ & -- \\
20 & 0.006 & 1.8~~~ & 0.150 \\
\bottomrule
\end{tabular}
\caption{Difference between the solutions on the two finest grids.}
\label{tab:grid}
\end{center}
\end{table}

The differences from the DVM in figure~\ref{fig:error} are computed as follows. Both profiles are centred at the density midpoint, the model profile is interpolated to the DVM nodes, and the root-mean-square difference over the nodes with $0.1\le\nh\le0.9$ in the DVM solution is divided by the range of the quantity, that is the difference between its largest and smallest values in the DVM solution.

\clearpage
\section{Results at Mach numbers of 3 and 20}
\label{app:figures}

\begin{figure}
\centering
\includegraphics[height=0.80\textheight]{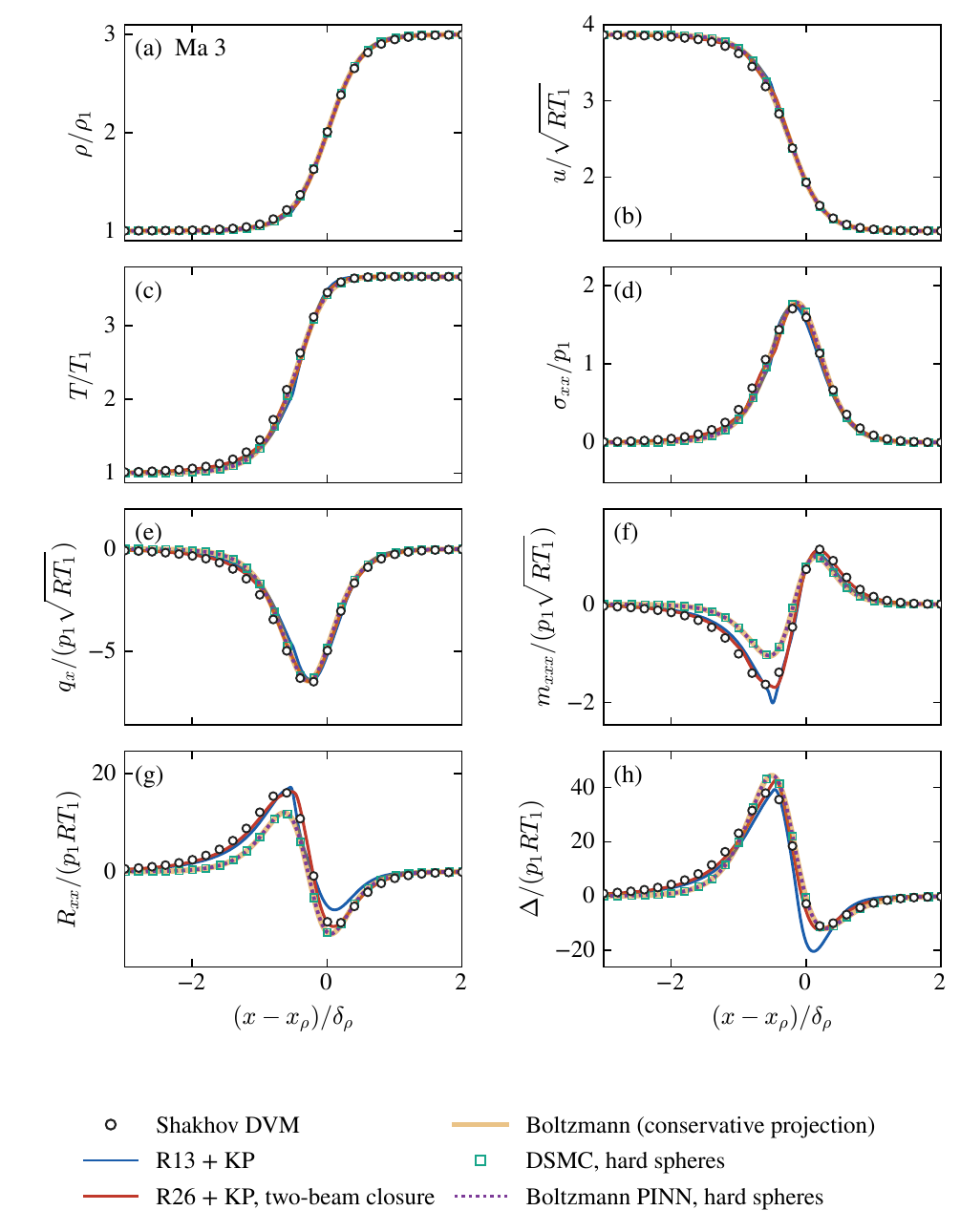}
\caption{As figure~\ref{fig:allmoments}, for $\Ma=3$.}
\label{fig:allmoments3}
\end{figure}

\begin{figure}
\centering
\includegraphics[height=0.80\textheight]{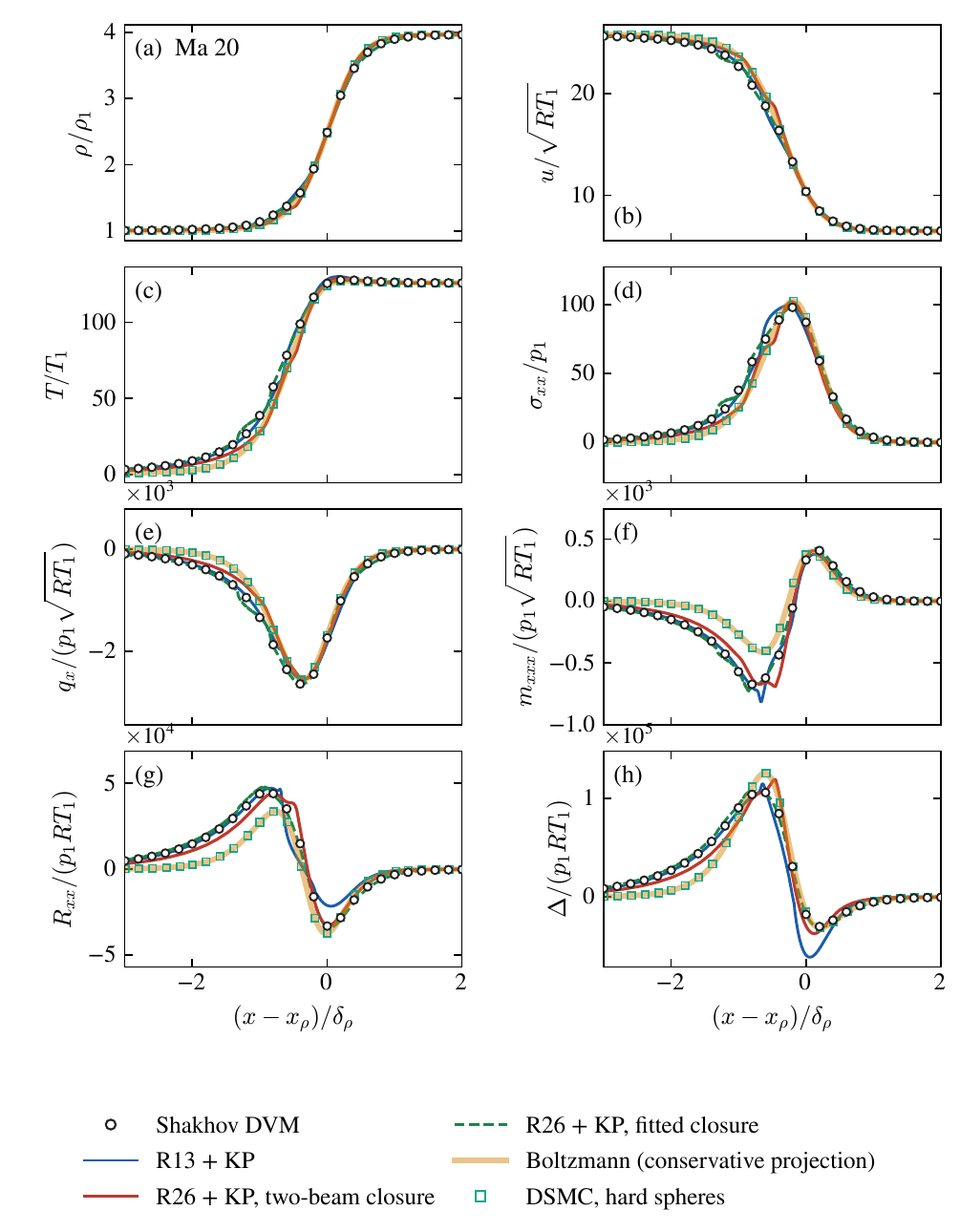}
\caption{As figure~\ref{fig:allmoments}, for $\Ma=20$.}
\label{fig:allmoments20}
\end{figure}

\begin{figure}
\centering
\includegraphics[width=0.95\textwidth]{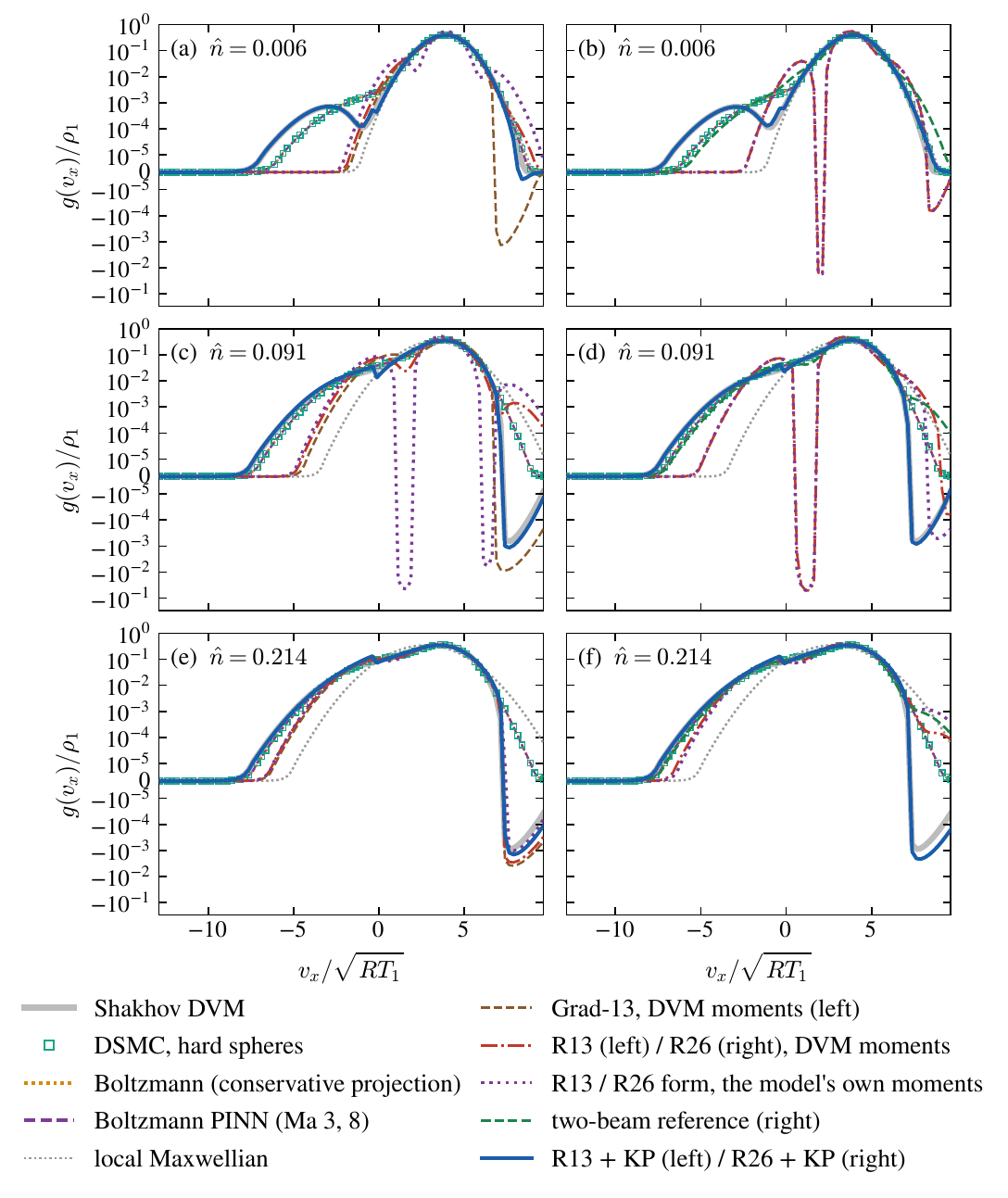}
\caption{As figure~\ref{fig:fdist}, for $\Ma=3$.}
\label{fig:fdist3}
\end{figure}

\begin{figure}
\centering
\includegraphics[width=0.95\textwidth]{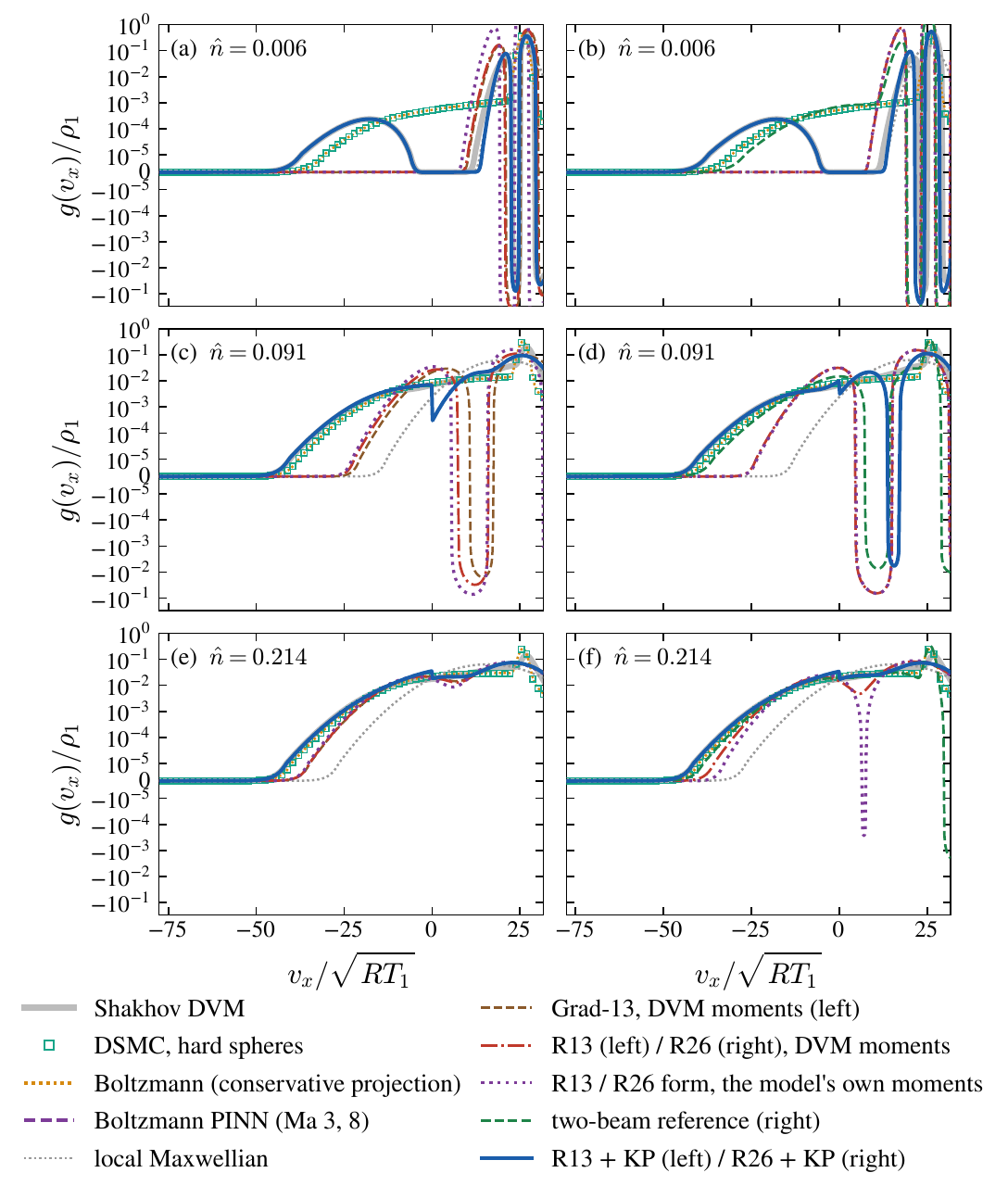}
\caption{As figure~\ref{fig:fdist}, for $\Ma=20$.}
\label{fig:fdist20}
\end{figure}

\begin{figure}
\centering
\includegraphics[width=0.5\textwidth]{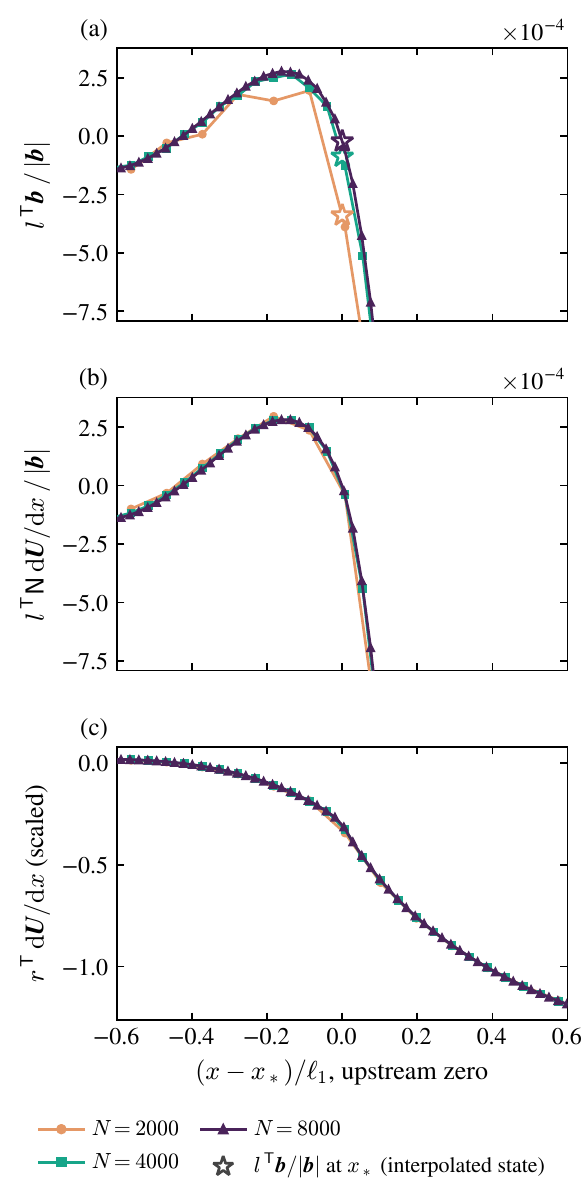}
\caption{As figure~\ref{fig:compat}, for $\Ma=3$. Only the upstream zero exists; panels (\textit{a})--(\textit{c}) correspond to (\textit{a}), (\textit{c}) and (\textit{e}) of figure~\ref{fig:compat}.}
\label{fig:compat3}
\end{figure}

\begin{figure}
\centering
\includegraphics[width=0.84\textwidth]{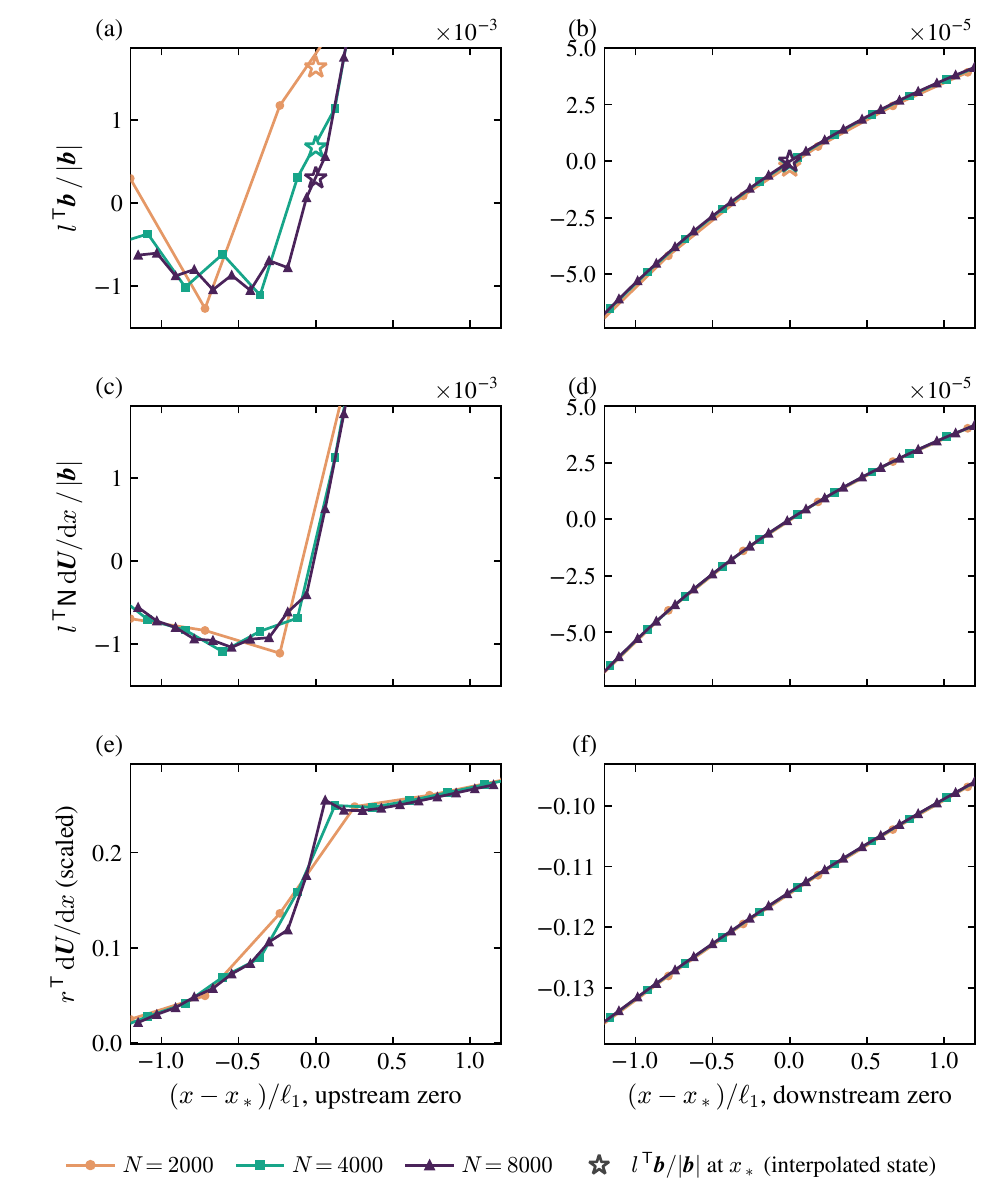}
\caption{As figure~\ref{fig:compat}, for $\Ma=20$.}
\label{fig:compat20}
\end{figure}

Figures~\ref{fig:allmoments3} to \ref{fig:compat20} repeat figures~\ref{fig:allmoments}, \ref{fig:fdist} and \ref{fig:compat} for $\Ma=3$ and $20$. The fitted-closure solution is not shown at $\Ma=3$, and there is no PINN solution at $\Ma=20$. At $\Ma=3$ the determinant of the gradient matrix has only the upstream zero, so figure~\ref{fig:compat3} has one column.

\clearpage

\bibliographystyle{jfm}
\bibliography{jfm}

\end{document}